\documentclass{sn-jnl}
\usepackage[compatibility=false]{caption}
\usepackage{a4wide}
\usepackage{amssymb}
\usepackage{amsthm}
\usepackage{amsfonts}
\usepackage{color}
\usepackage{comment}
\usepackage{graphicx}
\usepackage{graphicx,epstopdf}
\usepackage{mathtools}
\usepackage{mathrsfs}
\usepackage{multirow}
\usepackage{rotating}
\usepackage{enumerate}
\usepackage{epsfig}
\usepackage{setspace}
\usepackage{ragged2e}
\usepackage{blindtext}
\usepackage{lineno}
\usepackage{url}
\usepackage{caption}
\usepackage{subcaption}
\usepackage{physics}
\usepackage{lscape}
\usepackage{float}
\usepackage{booktabs}
\usepackage{array}
\newcolumntype{C}[1]{>{\centering\arraybackslash}m{#1}}
\usepackage[utf8]{inputenc}
\newtheorem{theorem}{Theorem}[section]

\newtheorem{lemma}[theorem]{Lemma}

\newtheorem{example}[theorem]{Example}
\newtheorem{remark}{Remark}

\newtheorem{corollary}[theorem]{Corollary}

\numberwithin{equation}{section}

\newtheorem{Conj}{Conjecture}
\usepackage{siunitx}
\DeclarePairedDelimiterXPP\BigOSI[2]%
  {\mathcal{O}}{(}{)}{}%
  {\SI{#1}{#2}}

\def\({\left(}
\def\){\right)}

\begin{document}
\title[]{Some recent results on biological control models with pest-predator dependent functional response and additional food}

\author[1]{\fnm{Aniket} \sur{Banerjee}}\email{aniket.banerjee@sorbonne-universite.fr}

\author[2]{\fnm{Kanishka} \sur{Goyal}}\email{kgoyal@iastate.edu}

\author[3]{\fnm{Saptarshi} \sur{Biswas}}\email{saptarshi.biswas9@gmail.com}

\author[2]{\fnm{Urvashi} \sur{Verma}}\email{uverma@iastate.edu}

\author*[2]{\fnm{Rana} \sur{D. Parshad}}\email{rparshad@iastate.edu}

\affil[1]{Sorbonne Université, Université Paris Cité, CNRS, Laboratoire Jacques-Louis Lions, LJLL, F-75005 Paris, France}

\affil[2]{Department of Mathematics, Iowa State University, Ames, IA 50011, USA}

\affil[3]{Department of Computer Science, Iowa State University, Ames, IA 50011, USA}

\abstract{An additional food source for an introduced predator is known to enhance biological pest control by reducing pest density. However, in some cases it can destabilise dynamics by causing unbounded predator growth. To this end, several models with an inhibitory term via predator interference have been proposed. We examine this trade-off using a predator--prey model in which additional food and predator interference are both present via a generalised predator-dependent functional response. Special cases of this model are the ratio-dependent, Beddington-DeAngelis, and Crowley-Martin responses. For the general model, we prove the pest-free state is globally asymptotically stable. We then investigate the Crowley--Martin response closely. Herein there can be as many as three interior equilibrium, and the system turns out to organise itself around a codimension-two Bogdanov-Takens point. We compute the normal form at this point and its unfolding. Furthermore, we compute an explicit first-order approximation of the homoclinic orbits near it and verify it against numerical continuation. Near the Bogdanov--Takens point the model produces saddle-node, Hopf, cusp, and homoclinic behaviour. We also study these models via the lens of deterministic chemical reaction network theory. This analysis leads us to conjecture a sharp bound between the deficiency of additional food provided systems with predator dependent functional response, and those without. Overall we find that predator interference is a stabilising factor, and discuss applications of our results to integrated pest management programs of practical interest.}


\maketitle

\section{Introduction}
Pests, pathogens, and weeds remain a major threat to crop production and food quality, and insect pests in particular are responsible for large losses in both the yield and the quality of agricultural produce. Pests are controlled mainly by chemical means, that is, by applying synthetic pesticides and insecticides such as DDT, BHC, aldrin, dieldrin, captan, and 2,4-D, all of which have seen drastic increases \cite{S03}, despite negative environmental effects. This reliance on chemicals has come at a cost. Many pesticides persist in the environment, accumulate along the food chain, and are hazardous to human health, which has made alternative approaches attractive. Biological control, in which natural enemies are introduced to keep pest populations in check, is one such approach. It fits naturally into a predator--prey setting, where the introduced enemy plays the role of the predator and the pest that of the prey. In the field, biological control is usually carried out in one of three ways: by conserving natural enemies already present, by introducing and establishing new ones (classical biological control), or by mass rearing enemies and releasing them periodically \cite{S04, S05, S06}. A drawback of biological control is that pests may not be fully suppressed, when the predation rate is low. One way to circumvent this and enhance a predators efficacy, is to supply it with an alternative, non-prey food source \cite{S07, S08, S09, S10, S11}. Field and laboratory studies report that such supplementary food can increase predator numbers and improve traits such as longevity, fecundity, and foraging ability, and so improve control of the pest. Several mathematical models have been proposed to study additional food as a tool for integrated pest management, and they show both what it can achieve and where it can fail \cite{S12, S13, S42, S16, S41}. A drawback of some of these models is that the predator population can grow without bound in regimes of parameter space (typically when the additional food is greater than some critical threshold) which is unrealistic and can lead to non-target effects on the larger ecosystem \cite{S47}. This suggests the inclusion of mechanisms that limit predator growth.

Mutual interference is one such mechanism: as predator density increases, encounters between them increase, lowering the per-capita predation rate, which in turn acts as a natural check on their growth.
It is thus defined as competition or behavioral disruption between members of the same predator species. This essentially causes a decrease in the per capita feeding rate, and has been modeled via several different functional responses \cite{arditi2004does}. Models with predator-dependent responses generally show a wider range of behaviour than models whose response depends on prey density alone \cite{S32a, S48, S55, S33, S02, S12, skalski2001functional}. Of these, the Crowley--Martin response is among the most general, because it accounts simultaneously for prey saturation, predator interference, and interference during handling; the ratio-dependent and Beddington--DeAngelis responses can be recovered from it as special cases \cite{mondal_complex_2024, tripathi_2020, roy_bistability_2025}. Models based on the Crowley--Martin response are known to admit bistability, multistability, and oscillations. These features are often tied to higher-codimension bifurcations, and in particular to the Bogdanov--Takens (BT) bifurcation, near which saddle-node bifurcations, Hopf bifurcations, and homoclinic orbits appear together \cite{bogdanov1976bifurcations, bogdanov1975versal, guckenheimer2013nonlinear}. Normal form and center manifold techniques are well established for analysing codimension-two bifurcations \cite{kuznetsov1998elements, perko1992global}. What has received less attention is their explicit use in ecological predator--prey models with additional food, and especially the explicit approximation of the homoclinic orbits that accompany the BT point \cite{beyn_numerical_1994, kuznetsov_improved_2014, bosschaert_interplay_2024, hdaibat16, kuznetsov_accurate_2015}. This is precisely the situation created by combining additional food, which helps the predator persist, with mutual interference, which checks its growth, and to the best of our knowledge has not been treated within a single general predator dependent functional-response framework - which is the problem we consider here. We work with a generalized pest--predator model with additional food whose functional response contains the ratio-dependent, Beddington--DeAngelis, and Crowley--Martin forms as particular cases. For this general model we prove that solutions are positive, uniformly bounded, and globally defined, and we determine the existence and local stability of the equilibria, together with conditions under which the prey-free equilibrium is globally asymptotically stable. We then specialize to the Crowley--Martin response. In this case the interior equilibria are the positive roots of a cubic, so the system can have as many as three of them, and we use this structure to derive the normal form of the Bogdanov--Takens bifurcation and its universal unfolding. Finally, we compute a first-order approximation of the homoclinic orbits that emerge from the BT point and check it against numerical continuation.

Note the literature has considered several additional food models with predator dependent functional response, but they are often considered with a slew of other factors, such as Allee effects, prey/predator refuge, fear \cite{prakash2026prey, kumar2018predator, thirthar2022fear} - making it difficult to parse out the interplay of purely the additional food and interference. This is also one of our primary goals herein. AF models with certain predator dependent functional responses have been considered. These are primarily of Beddington--DeAngelis type \cite{S02}, and ratio dependent type \cite{kumar2018predator}. The analysis in \cite{S02} focused on (i) high interference and (ii) low interference. In (i), there is always one unique interior equilibrium - if a feasible pest-free equilibrium exists, it is a saddle. Thus, from the point of view of pest eradication, high predator interference is not ideal. In that no matter what quality and/or quantity of additional food is chosen, the pest eradication state cannot be (even locally) attracting. In case (ii), it was foremost shown that the predator density is always bounded. Also, there can exist one unique interior equilibrium, as long as the additional food is less than some parametric threshold. Importantly, a pest-free equilibrium can coexist with the interior equilibrium - in that case, the pest-free equilibrium is always a saddle. This state is globally stable if additional food is greater than some parametric threshold.
 In \cite{BWP26} we show a much tighter window on the quantities of AF needed for pest eradication. In particular, we find that the system can possess up to two coexistence equilibrium states. We show that the change of stability of the axial (pest-free) equilibrium from local to global can occur through the saddle node bifurcation, which is a different route to the stability change than the transcritical bifurcation route reported in \cite{S16}.
Herein several parallels with \cite{kumar2018predator, S02}, can be drawn with the Crowley--Martin type response. The Beddington--DeAngelis response with AF, or ratio dependent response with AF, can only lead to at most 2 interior equilibrium, as the predator equilibrium, is a straight line - but the Crowley--Martin response can yield up to 3 interior equilibrium, see Fig. \ref{fig:three_eq}. Thus essentially, all the dynamics generated by the Beddington--DeAngelis or ratio dependent response can be generated by the Crowley--Martin as well; however, there are several dynamics that the Crowley--Martin is able to generate which is not possible with Beddington--DeAngelis or ratio dependent responses. 

It is also important to understand the bifurcation structure of AF models, particularly when key parameters are varied \cite{kuznetsov1998elements, perko2013differential}. Existing studies on AF models have primarily focused on codimension-one bifurcations \cite{SP07, SPV18, ananth2021influence, ananth2021optimal}. While higher-codimension bifurcations have only recently been explored in AF mediated predator competition models with Type II functional response \cite{parshad2023additional, verma2026t, goyal2026additional}. These higher-codimension bifurcations play a crucial role in understanding the complex dynamics of such models, and are important for biologists, who want to control experiments by varying multiple control parameters. However, these models, particularly with predator dependent responses, lack a detailed investigation concerning higher codimensional bifurcations. Motivated by this gap, we investigate richer dynamics, than the usual co-dimensional one bifurcation (such as higher-codimension BT bifurcation) in AF model with predator dependent functional response, from the lens of Chemical Reaction Network Theory (CRNT) \cite{Shapiro_MassActionGibbsFunction_DCRNT_EquilibriumComputation, Aris1965_DCRNT, Krambeck1970_DCRNT}. CRNT studies how chemical species behave within a system of chemical reactions, known as a Chemical Reaction Network (CRN) \cite{Feinberg1972_complex_balalnce_DCRNT, HornJackson1972_complex_balancing}. One widely studied mathematical model in this context is the Deterministic Chemical Reaction Network (DCRN), whose behavior is governed by a system of Ordinary Differential Equations (ODEs) \cite{Bournez2021_survey_analog, EpsteinPojman_CRN_book, computability_dcrn}. Specifically, the ODEs represent the rate equations for the underlying kinetic system of the chemical reactions associated with each species. The rate equation for each species represents the rate of change in the species' concentration over time as the reaction progresses.

Earlier works by Horn \cite{Horn1972_deficiency_zero}, Jackson \cite{HornJackson1972_complex_balancing}, and Feinberg \cite{Feinberg1995_deficiency_one, FEINBERG198059_deficiency_one, FEINBERG19872229_deficiency_one} introduced the concept of deficiency, represented as $d$. They also presented significant findings known as the Deficiency Zero and Deficiency One theorems. These deficiency theorems offer a well-defined framework for understanding the stability of certain CRNs based on their deficiency values. Deficiency links the linear-algebraic and graph-theoretic concepts of the underlying reaction network to its dynamics. Intuitively, deficiency highlights the linear independence of the reaction vectors and reflects the network's dynamical complexity. However, for the deficiency theorems to be applicable, we require the CRN in question to be of (i) low deficiency and (ii) of weakly reversible type.  It is unclear what links a higher-deficiency CRN to the (higher-co-dimensional) bifurcation structure it might possess. To this end recent work has investigated the links between a CRN say $N$ and making additions to this (such as via adding more reactions) to yield a new (often enlarged) CRN, say $N^{'}$, in terms of the links between the equilibrium and bifurcation structure of the two CRN's, \cite{gutierrez2023deficiency, banaji2025inheritance, banaji2026positive}. We are much inspired by these works, and note that the CRN's considered therein are of polynomial type.
Biological control models on the other hand (which are essentially modeled as Predator-prey systems) fall into classes of CRNs, where the reaction terms are of rational function (Holling) type. Thus, in the current manuscript, we will link the deficiency of the concerned predator-prey system, when viewed through the lens of CRN technology, to the dynamics of the AF mediated predator-prey system, and its deficiency. This is accomplished via a series of computations that then yield certain conjectures, via recently developed software toolkit called \textit{CRNTAnalysis}, \cite{Biswas_CRNTAnalysis_Chemical_Reaction}. 

 Section~\ref{generic_model} treats the generic model and the stability of its equilibria. Section~\ref{CM_section} takes up the Crowley--Martin case and studies how the dynamics depend on the additional food $\xi$ and the mutual interference $c$. In Section~\ref{gbs4} we derive the codimension-two Bogdanov--Takens normal form and approximate the homoclinic orbit. Section~\ref{crn5} introduces CRN theory and compares the deficiency of the AF models to the non AF case.
Lastly, section~\ref{discussion} discusses applications of our results to biological control programs, and points to some directions for future work.

\section{pest-predator dependent functional response additional food model}\label{generic_model}

In this section, we formulate and propose a generalized pest-predator dependent functional response model that unifies several classical functional responses, including the ratio-dependent, Beddington-DeAngelis, and Crowley-Martin forms. The model is given by
\begin{equation}\label{eq:general_model}
\begin{aligned}
\frac{dx}{dt} &= x\left(1-\frac{x}{k}\right) - yF(x,y,\xi),\\
\frac{dy}{dt} &= \beta yG(x,y,\xi) - d y,
\end{aligned}
\end{equation}
where $x(t)$ and $y(t)$ denote the densities of the resource (prey) and consumer (predator) populations, respectively. The parameter $k>0$ represents the environmental carrying capacity of the resource, $\beta>0$ is the conversion efficiency, and $d>0$ denotes the predator mortality rate.

The term $\xi \ge 0$ represents an additional refuge or constant resource input available to the predator and is incorporated into the functional response.

Throughout the analysis we assume that the functional responses $F(x,y,\xi)$ and $G(x,y,\xi)$ satisfy the following conditions:
\begin{itemize}
\item[(A1)] $F,G \in C^1(\mathbb{R}_+^2)$ and $F(x,y,\xi)\ge0$ for $x,y\ge0$;
\item[(A2)] $F,G$ are bounded for bounded $x$ and $y$.
\item[(A3)] $F_y, G_y < 0$, $\forall x,y > 0$
\item[(A4)] $G_x,F_x >0,$ $\forall x,y > 0$
\end{itemize}

\begin{equation}\label{eq:limits}
    \lim_{x\to0} F_y(x,y,\xi) = 0; 
    \lim_{y\to0} F_x(x,y,0) = 1;
    \lim_{x\to0} G_y(x,y,0) = 0;
\end{equation}

The most generic special functional response can be taken as the Crowley-Martin functional response which can help in deriving some other functional responses.

The generic functional response can be modeled as
\begin{equation}\label{eq:general_FR}
F(x,y,\xi)=
\frac{x}{1 + a(x+\xi) + b y + c(x+\xi)y}, 
G(x,y,\xi)=
\frac{x+\xi}{1 + a(x+\xi) + b y + c(x+\xi)y}
\end{equation}

where $a,b,c \ge 0$ are constants representing handling time effects and predator interference.

This formulation captures multiple biologically relevant mechanisms within a single framework.

\textbf{Beddington--DeAngelis functional response : }
If we set $c=0$ in \eqref{eq:general_FR} yields
\[
G(x,y)=\frac{x+\xi}{1 + a(x+\xi) + b y},
\]
which corresponds to the classical Beddington--DeAngelis functional response accounting for predator interference outside handling time.

\textbf{Crowley--Martin functional response : }
For $c>0$, the functional response
\[
G(x,y)=\frac{x+\xi}{1 + a(x+\xi) + b y + c(x+\xi)y}
\]
represents the Crowley--Martin form, where predator interference occurs during the handling process.

\textbf{Ratio-dependent functional response : }

The ratio-dependent functional response
\[
G(x,y)=\frac{x+\xi}{\alpha y + x + \xi}
\]
is obtained as a scaling limit of \eqref{eq:general_FR} when
\[
1 \ll a(x+\xi), \qquad 1 \ll b y,
\]
leading to dominance of interference terms and a dependence on the ratio $(x+\xi)/y$.

In the subsequent subsections, we analyze the existence and stability of equilibria for the general model and illustrate how the choice of functional response influences the qualitative dynamics.

\subsection{Positivity, uniqueness, and boundedness of solutions}

In this section, we establish the well-posedness of system \eqref{eq:general_model} by proving positivity, existence, uniqueness, and uniform boundedness of solutions.

\begin{theorem}
The nonnegative quadrant $\mathbb{R}_+^2$ is positively invariant under the flow of system \eqref{eq:general_model}.  
In particular, if $x(0)>0$ and $y(0)>0$, then $x(t)>0$ and $y(t)>0$ for all $t \in (0,T_{\max})$.
\end{theorem}

\begin{proof}
We examine the vector field on the boundary of $\mathbb{R}_+^2$.

\emph{(i) On the boundary $x=0$:}  
From \eqref{eq:general_model},
\[
\left.\frac{dx}{dt}\right|_{x=0}
= -yF(0,y,\xi).
\]
By assumption (A1), $F(0,y,\xi)\ge0$, hence $\dot{x}\le0$. Therefore, trajectories cannot cross from $x\ge0$ into $x<0$.

\emph{(ii) On the boundary $y=0$:}  
Similarly,
\[
\left.\frac{dy}{dt}\right|_{y=0}=0,
\]
so trajectories cannot cross into the region $y<0$.

Thus, $\mathbb{R}_+^2$ is positively invariant. Since the vector field is continuous, solutions starting in the interior remain strictly positive.
\end{proof}

\begin{theorem}[Uniform boundedness of solutions]
All solutions of system \eqref{eq:general_model} with initial conditions in $\mathbb{R}_+^2$ are uniformly bounded.
\end{theorem}

\begin{proof}
We first establish the boundedness of the prey population.  
From the first equation of \eqref{eq:general_model},
\[
\frac{dx}{dt}
= x\left(1-\frac{x}{k}\right) - yF(x,y,\xi)
\le x\left(1-\frac{x}{k}\right).
\]
The comparison principle implies
\[
\limsup_{t\to\infty} x(t) \le k.
\]

Next, consider the predator population. Since $x(t)$ is bounded and $F,G$ are bounded on bounded sets by assumption (A2), there exists a constant $M>0$ such that
\[
0 \le G(x,y,\xi) \le M
\quad \text{for all sufficiently large } t.
\]
Then
\[
\frac{dy}{dt}
= \beta yG(x,y,\xi) - d y
\le (\beta M - d)y.
\]

If $\beta M \le d$, then $y(t)$ decays exponentially and is bounded.  
If $\beta M > d$, define the auxiliary function
\[
W(t)=x(t)+\frac{1}{\beta}y(t).
\]
Differentiating along solutions of \eqref{eq:general_model} gives
\[
\frac{dW}{dt}
= x\left(1-\frac{x}{k}\right) - \frac{d}{\beta}y
\le \frac{k}{4},
\]
since the maximum of $x(1-x/k)$ occurs at $x=k/2$ and equals $k/4$.

Integrating yields
\[
W(t) \le W(0)+\frac{k}{4}t,
\]
which implies that $y(t)$ remains bounded whenever $x(t)$ is bounded. Hence, both populations are uniformly bounded.

Therefore, solutions of \eqref{eq:general_model} exist globally, i.e., $T_{\max}=\infty$, and are uniformly bounded in $\mathbb{R}_+^2$.
\end{proof}

\begin{corollary}[Global existence]
System \eqref{eq:general_model} admits a unique global solution for every initial condition $(x(0),y(0)) \in \mathbb{R}_+^2$.
\end{corollary}

\subsection{Existence of equilibrium points}

In this section, we establish the existence of all biologically relevant equilibria of system \eqref{eq:general_model}.

\begin{theorem}[Existence of equilibria]
System \eqref{eq:general_model} admits the following equilibrium points in $\mathbb{R}_+^2$:

\begin{itemize}
\item[(i)] The trivial equilibrium $E_0=(0,0)$;

\item[(ii)] The pest-free (predator-free) equilibrium
\[
E_1=(k,0);
\]

\item[(iii)] The predator-only (prey-free) equilibrium
\[
E_2=(0,y^*),
\]
which exists if and only if there exists $y^*>0$ such that
\[
G(0,y^*,\xi)=\frac{d}{\beta};
\]

\item[(iv)] A coexistence equilibrium
\[
E_*=(x_*,y_*),
\qquad x_*,y_*>0,
\]
where $(x_*,y_*)$ satisfies
\begin{equation}\label{eq:coexistence_equilibrium}
\beta G(x_*,y_*,\xi)=d,
\qquad
y_*=\frac{x_*\left(1-\frac{x_*}{k}\right)}{F(x_*,y_*,\xi)}.
\end{equation}
\end{itemize}
\end{theorem}

\begin{proof}
Equilibria of system \eqref{eq:general_model} satisfy
\begin{equation}\label{eq:equilibrium_conditions}
x\left(1-\frac{x}{k}\right)-yF(x,y,\xi)=0,
\qquad
y\big(\beta G(x,y,\xi)-d\big)=0.
\end{equation}

The trivial and predator-free states are trivially found.\\
If $x=0$ and $y>0$, the first equation in \eqref{eq:equilibrium_conditions} is satisfied since $F(0,y,\xi)=0$ by assumption, while the second equation reduces to
\[
\beta G(0,y,\xi)=d.
\]
Hence, a predator-only (prey-free) equilibrium $E_2=(0,y^*)$ exists if and only if this condition holds.

Finally, if $x>0$ and $y>0$, equations \eqref{eq:equilibrium_conditions} imply
\[
\beta G(x,y,\xi)=d,
\qquad
y=\frac{x\left(1-\frac{x}{k}\right)}{F(x,y,\xi)},
\]
which define the coexistence equilibrium $E_*=(x_*,y_*)$.
\end{proof}

\subsection{Local stability of the equilibrium points}

In this subsection, we investigate the local stability properties of the equilibria of system \eqref{eq:general_model}.

The Jacobian matrix of system \eqref{eq:general_model} at an arbitrary point $(x,y)\in\mathbb{R}_+^2$ is given by
\[
J(x,y)=
\begin{pmatrix}
1-\dfrac{2x}{k}-yF_x(x,y,\xi) & -F(x,y,\xi)-yF_y(x,y,\xi)\\[8pt]
\beta yG_x(x,y,\xi) & \beta G(x,y,\xi)+\beta yG_y(x,y,\xi)-d
\end{pmatrix}.
\]

\begin{theorem}
The trivial equilibrium $E_0=(0,0)$ of system \eqref{eq:general_model} is a saddle point if $\beta G(0,0,\xi)<d$ else unstable node.
\end{theorem}

\begin{proof}
Evaluating the Jacobian at $E_0$, and using the assumptions
\[
\lim_{x\to0}F_y(x,y,\xi)=0,
\qquad
\lim_{x\to0}G_y(x,y,\xi)=0,
\]

we obtain
\[
J(E_0)=
\begin{pmatrix}
1 & 0\\
0 & -d+\beta G(0,0,\xi)
\end{pmatrix}.
\]
The eigenvalues are $\lambda_1=1>0$ and $\lambda_2=-d+\beta G(0,0,\xi)$, implying that $E_0$ is a saddle point if $-d+\beta G(0,0,\xi)<0$.
\end{proof}

\begin{theorem}
The predator-free equilibrium $E_1=(k,0)$ is locally asymptotically stable if
\[
\beta G(k,0,\xi)<d,
\]
and unstable if
\[
\beta G(k,0,\xi)>d.
\]
\end{theorem}

\begin{proof}
Evaluating the Jacobian at $E_1=(k,0)$ yields
\[
J(E_1)=
\begin{pmatrix}
-1 & -F(k,0,\xi)\\
0 & \beta G(k,0,\xi)-d
\end{pmatrix}.
\]
The eigenvalues are
\[
\lambda_1=-1, \qquad \lambda_2=\beta G(k,0,\xi)-d.
\]
Hence $E_1$ is locally asymptotically stable if $\beta G(k,0,\xi)<d$, and unstable otherwise.
\end{proof}

\begin{theorem}
Assume that the prey-free equilibrium $E_2=(0,y^*)$ exists, i.e.,
\[
G(0,y^*,\xi)=\frac{d}{\beta}.
\]
Then $E_2$ is locally asymptotically stable if
\[
1-y^*F_x(0,y^*,\xi)<0,
\]
and unstable if
\[
1-y^*F_x(0,y^*,\xi)>0.
\]
\end{theorem}

\begin{proof}
Evaluating the Jacobian at $E_2=(0,y^*)$ and using the equilibrium condition $\beta G(0,y^*,\xi)=d$, we obtain

\[
J(E_2)=
\begin{pmatrix}
1-y^*F_x(0,y^*,\xi) & -y^*F_y(0,y^*,\xi)\\
\beta y^*G_x(0,y^*,\xi) & \beta y^*G_y(0,y^*,\xi)
\end{pmatrix}.
\]
By assumption (A3), $F_y(0,y^*,\xi)=0$ and $G_y<0$, hence $\operatorname{tr}(J(E_2))<0$ if and only if
$1-y^*F_x(0,y^*,\xi)<0$.  
The determinant is positive under the same condition, yielding the stated result.
\end{proof}

\begin{theorem}
Let $E_*=(x_*,y_*)$ be a coexistence (interior) equilibrium of system 
\begin{equation}\label{eq:general_model1}
\begin{aligned}
\dot x &= x\Bigl(1-\frac{x}{k}\Bigr) - y F(x,y,\xi),\\
\dot y &= y\bigl(\beta G(x,y,\xi)-d\bigr),
\end{aligned}
\end{equation}
with general functional responses $F(x,y,\xi)$ and $G(x,y,\xi)$ satisfying assumptions (A1)--(A4). 
Then $E_*$ is locally asymptotically stable if
\[
\operatorname{tr}(J(E_*))<0 \quad \text{and} \quad \det(J(E_*))>0,
\]
where the Jacobian $J(E_*)$ has
\begin{align}
\operatorname{tr}(J(E_*)) &= 1 - \frac{2x_*}{k} - y_* F_x(x_*,y_*,\xi) + \beta y_* G_y(x_*,y_*,\xi),\\
\det(J(E_*)) &= \big(1-\frac{2x_*}{k}-y_* F_x(x_*,y_*,\xi)\big)\, (\beta y_* G_y(x_*,y_*,\xi)) 
- \big(-F(x_*,y_*,\xi)-y_* F_y(x_*,y_*,\xi)\big)\, (\beta y_* G_x(x_*,y_*,\xi)).
\end{align}
Moreover, a Hopf bifurcation occurs when
\[
\operatorname{tr}(J(E_*)) = 0 \quad \text{and} \quad \det(J(E_*))>0.
\]
\end{theorem}

\begin{proof}
The Jacobian matrix of system \eqref{eq:general_model} at an arbitrary point $(x,y)$ is
\[
J(x,y) =
\begin{pmatrix}
\frac{\partial \dot x}{\partial x} & \frac{\partial \dot x}{\partial y} \\
\frac{\partial \dot y}{\partial x} & \frac{\partial \dot y}{\partial y}
\end{pmatrix}
=
\begin{pmatrix}
1-2x/k - y F_x(x,y,\xi) & -F(x,y,\xi)-y F_y(x,y,\xi) \\
y \beta G_x(x,y,\xi) & \beta G(x,y,\xi)-d + \beta y G_y(x,y,\xi)
\end{pmatrix}.
\]

At a coexistence equilibrium $E_*=(x_*,y_*)$, we have $\beta G(x_*,y_*,\xi)-d=0$, so
\[
J_{22}(E_*) = \beta y_* G_y(x_*,y_*,\xi), \quad J_{11}(E_*) = 1-2x_*/k - y_* F_x(x_*,y_*,\xi),
\]
\[
J_{12}(E_*) = -F(x_*,y_*,\xi) - y_* F_y(x_*,y_*,\xi), \quad J_{21}(E_*) = \beta y_* G_x(x_*,y_*,\xi).
\]

By standard linearization theory, a two-dimensional equilibrium is locally asymptotically stable if and only if all eigenvalues of $J(E_*)$ have negative real parts. For a $2\times 2$ matrix, this occurs precisely when
\[
\operatorname{tr}(J(E_*)) = J_{11} + J_{22} < 0, \quad \det(J(E_*)) = J_{11}J_{22} - J_{12} J_{21} > 0.
\]

Substituting the entries of $J(E_*)$, we obtain
\[
\operatorname{tr}(J(E_*)) = 1 - \frac{2x_*}{k} - y_* F_x(x_*,y_*,\xi) + \beta y_* G_y(x_*,y_*,\xi),
\]
\[
\det(J(E_*)) = \big(1-\frac{2x_*}{k}-y_* F_x(x_*,y_*,\xi)\big)(\beta y_* G_y(x_*,y_*,\xi)) - \big(-F(x_*,y_*,\xi)-y_* F_y(x_*,y_*,\xi)\big)(\beta y_* G_x(x_*,y_*,\xi)).
\]

Finally, a Hopf bifurcation occurs when a pair of complex conjugate eigenvalues crosses the imaginary axis. For a $2\times 2$ matrix, this happens when
\[
\operatorname{tr}(J(E_*)) = 0 \quad \text{and} \quad \det(J(E_*))>0,
\]
so that the eigenvalues are purely imaginary: $\lambda = \pm i \sqrt{\det(J(E_*))}$. Additional transversality conditions may be checked for specific functional responses.

This completes the proof.
\end{proof}

\subsection{Global stability of the prey-free equilibrium}

\begin{theorem}\label{thm:global}
In addition to the standing assumptions \textup{(A1)}--\textup{(A4)}, the limit relations
\eqref{eq:limits} and the model-consistency identity $F(0,y,\xi)=0$ for all $y\ge0$,
suppose there exist constants $\varepsilon_0>0$, $M>y_\ast$ and $\rho\in(0,y_\ast)$ such that
\begin{align}
&\textup{(B)}\quad \beta\,G(x,M,\xi)<d \quad\text{for all }x\in[0,\,k+\varepsilon_0];
\label{eq:B}\\[2pt]
&\textup{(H)}\quad
   \Phi:=\inf_{\substack{0<x\le k+\varepsilon_0\\[1pt]\rho\le y\le M}}
   \frac{y\,F(x,y,\xi)}{x}\;>\;1,
\label{eq:H}
\end{align}
where the quotient is extended continuously to $x=0^{+}$ by $y\,F_x(0,y,\xi)$, using
$F(0,y,\xi)=0$. Then the pest-free equilibrium $E_2=(0,y_\ast)$ is globally asymptotically
stable in $\mathbb{R}^2_{+,*}:=\{(x,y):x\ge0,\ y>0\}$: it is Lyapunov stable, and every solution
with $x(0)\ge0$, $y(0)>0$ satisfies $(x(t),y(t))\to(0,y^*)$ as $t\to\infty$.
\end{theorem}

\begin{proof}
Let $(x(t),y(t))$ be the solution issuing from $x(0)\ge0$, $y(0)>0$. By \textup{(A1)} the
vector field is $C^1$, so the solution exists, is unique, and depends continuously on the
data on its maximal interval of existence; global existence on $[0,\infty)$ will follow
from the a priori bounds established below.

\medskip
\emph{Invariance, boundedness, and an absorbing set.}
Since $\dot y=y\left(\beta G-d\right)$, the line $\{y=0\}$ is invariant, so uniqueness
forces $y(t)>0$ for all $t$ whenever $y(0)>0$; and since $F(0,y,\xi)=0$ gives
$\dot x|_{x=0}=-y\,F(0,y,\xi)=0$, the line $\{x=0\}$ is invariant, so $x(t)\ge0$. Thus
$\mathbb{R}^2_{+,*}$ is positively invariant. Because $F\ge0$ and $y>0$ yield
$\dot x\le x(1-x/k)$, comparison with the logistic equation $\dot u=u(1-u/k)$,
$u(0)=x(0)$, gives $x(t)\le u(t)$ \cite{hale2009ordinary}, whence
\begin{equation}\label{eq:xbound}
\limsup_{t\to\infty} x(t)\le k
\qquad\text{and}\qquad x(t)<k+\varepsilon_0\ \text{ for } t\ge T_1 .
\end{equation}
On the compact interval $[0,k+\varepsilon_0]$ the map $y\mapsto\beta G(x,y,\xi)-d$ is
strictly decreasing by \textup{(A3)}, and by \textup{(B)} it is negative at $y=M$; hence
$\eta:=-\max_{x\in[0,k+\varepsilon_0]}\bigl(\beta G(x,M,\xi)-d\bigr)>0$. Consequently,
for $t\ge T_1$ and $y\ge M$,
\[
\dot y=y\bigl(\beta G(x,y,\xi)-d\bigr)\le y\bigl(\beta G(x,M,\xi)-d\bigr)\le-\eta\,y\le-\eta M<0,
\]
so $y$ decreases at least linearly while $y\ge M$; the set $\{y\le M\}$ is therefore
positively invariant for $t\ge T_1$ and is entered in finite time. In particular there is
$T_2\ge T_1$ with
\begin{equation}\label{eq:absorb}
0<y(t)\le M,\qquad 0\le x(t)<k+\varepsilon_0\qquad(t\ge T_2),
\end{equation}
so the compact rectangle $\mathcal B=[0,k+\varepsilon_0]\times[0,M]$ is absorbing and, in
particular, the solution is bounded and exists for all $t\ge0$.

\medskip
\emph{Uniform persistence of the predator.}
By \textup{(A4)}, $G_x>0$, so $G(x,y,\xi)\ge G(0,y,\xi)$ for every $x\ge0$, and hence, for
all $t\ge0$,
\begin{equation}\label{eq:ylower}
\dot y\ \ge\ y\,g(y),\qquad g(y):=\beta G(0,y,\xi)-d .
\end{equation}
The function $\phi(y):=y\,g(y)$ is locally Lipschitz (as $G\in C^1$); by \textup{(A3)}, $g$
is strictly decreasing with $g(y_\ast)=0$, so $y_\ast$ is the unique positive equilibrium
of $\dot z=z\,g(z)$ and is globally attracting on $(0,\infty)$. Comparing \eqref{eq:ylower}
with the solution $z$ of $\dot z=z\,g(z)$, $z(0)=y(0)$, gives $y(t)\ge z(t)\to y_\ast$
\cite{hale2009ordinary}, so that
\begin{equation}\label{eq:persist}
\liminf_{t\to\infty} y(t)\ \ge\ y_\ast .
\end{equation}
As $\rho<y^\ast$, there is $T_3\ge T_2$ with $y(t)\ge\rho$ for all $t\ge T_3$; combined with
\eqref{eq:absorb}, the trajectory satisfies $0\le x(t)<k+\varepsilon_0$ and
$\rho\le y(t)\le M$ for $t\ge T_3$.

\medskip
\emph{Extinction of the pest.}
For the quotient appearing in \textup{(H)} write, for $x>0$,
\begin{equation}\label{eq:integralrep}
\frac{F(x,y,\xi)}{x}=\int_0^1 F_x(sx,y,\xi)\,ds ,
\end{equation}
which, since $F_x$ is continuous, extends jointly continuously to $x=0$ with value
$F_x(0,y,\xi)$. Thus $(x,y)\mapsto y\,F(x,y,\xi)/x$ is continuous on the compact set
$[0,k+\varepsilon_0]\times[\rho,M]$, the infimum $\Phi$ in \eqref{eq:H} is attained, and the
extension used there is legitimate. If $x(t_0)=0$ for some $t_0$ then $x\equiv0$ by
invariance and extinction is immediate; otherwise $x(t)>0$ for all $t$, and for $t\ge T_3$
the point $(x(t),y(t))$ lies in the region over which $\Phi$ is taken, so
\[
\frac{\dot x(t)}{x(t)}
=\Bigl(1-\frac{x(t)}{k}\Bigr)-\frac{y(t)\,F(x(t),y(t),\xi)}{x(t)}
\ \le\ 1-\Phi<0 .
\]
Integrating,
\begin{equation}\label{eq:xdecay}
0<x(t)\ \le\ x(T_3)\,e^{(1-\Phi)(t-T_3)}\ \xrightarrow[t\to\infty]{}\ 0 ,
\end{equation}
and, the bound being monotonically decreasing, $x(t)$ stays below any prescribed level once
it falls beneath it.

\medskip
\emph{Convergence of the predator.}
Fix $\sigma\in(0,\varepsilon_0]$ and set $g_\sigma(y):=\beta G(\sigma,y,\xi)-d$, which
is strictly decreasing in $y$ by \textup{(A3)}. Since $G_x>0$,
$g_\sigma(y_\ast)>\beta G(0,y_\ast,\xi)-d=0$, while $g_\sigma(M)<0$ by \textup{(B)}
(as $\sigma\le\varepsilon_0\le k+\varepsilon_0$); by strict monotonicity $g_\sigma$ has a
unique root $(y_\ast)_\sigma\in(y_\ast,M)$, globally attracting for $\dot w=w\,g_\sigma(w)$ on
$(0,\infty)$. By \eqref{eq:xdecay} there is $T_\sigma\ge T_3$ with $x(t)\le\sigma$ for all
$t\ge T_\sigma$, and then $G_x>0$ gives $\dot y\le y\,g_\sigma(y)$ on $[T_\sigma,\infty)$;
comparison with $\dot w=w\,g_\sigma(w)$, $w(T_\sigma)=y(T_\sigma)$, yields $y(t)\le w(t)\to
(y_\ast)_\sigma$, hence $\limsup_{t\to\infty}y(t)\le (y_\ast)_\sigma$. Now
$\Psi(\sigma,y):=\beta G(\sigma,y,\xi)-d$ is $C^1$ with $\Psi(0,y_\ast)=0$ and
$\partial_y\Psi=\beta G_y<0$, so by the implicit function theorem there is a $C^1$ map
$\sigma\mapsto (y_\ast)_\sigma$ on a right-neighborhood of $\sigma=0$ with $(y_\ast)_0=y_\ast$;
by uniqueness of the root this branch coincides with the $(y_\ast)_\sigma$ above, and
$(y_\ast)_\sigma\to y_\ast$ as $\sigma\to0^{+}$. Since $\limsup_{t\to\infty}y(t)\le
(y_\ast)_\sigma$ for every such $\sigma$, letting $\sigma\to0^{+}$ gives
\begin{equation}\label{eq:yupper}
\limsup_{t\to\infty} y(t)\ \le\ y_\ast .
\end{equation}
Together, \eqref{eq:persist} and \eqref{eq:yupper} give $y(t)\to y^\ast$, and with
\eqref{eq:xdecay} this proves global attractivity of $E_2$ in $\mathbb{R}^2_{+,*}$.

\medskip
\emph{Lyapunov stability and conclusion.}
Linearizing at $E_2=(0,y^\ast)$ and using $F(0,y^\ast,\xi)=0$, the limit relation
$F_y(0,y_\ast,\xi)=\lim_{x\to0}F_y(x,y_\ast,\xi)=0$, and $\beta G(0,y_\ast,\xi)=d$, the
Jacobian is lower triangular,
\[
J(E_2)=
\begin{pmatrix}
1-y_\ast F_x(0,y_\ast,\xi) & 0\\[4pt]
\beta y_\ast G_x(0,y_\ast,\xi) & \beta y_\ast G_y(0,y_\ast,\xi)
\end{pmatrix},
\]
with eigenvalues $\lambda_1=1-y_\ast F_x(0,y_\ast,\xi)$ and
$\lambda_2=\beta y_\ast G_y(0,y_\ast,\xi)$. By \textup{(A3)}, $\lambda_2<0$; and evaluating
the continuous extension in \textup{(H)} at $(x,y)=(0^{+},y_\ast)$ gives
$y_\ast F_x(0,y_\ast,\xi)\ge\Phi>1$, so $\lambda_1\le1-\Phi<0$. Both eigenvalues lie in the
open left half-plane, so $E_2$ is a hyperbolic sink and therefore Lyapunov stable
\cite{hartman2002ordinary}. Global attractivity together with Lyapunov stability shows that
$E_2=(0,y_\ast)$ is globally asymptotically stable in $\mathbb{R}^2_{+,*}$.
\end{proof}

\section{Crowley-Martin additional food model}\label{CM_section}

To study in detail the global bifurcation dynamics of the pest dependent additional food models we consider the most generic functional response i.e. the Crowley-Martin functional response with the additional food strategy.  

\begin{equation}\label{eq:CM_model}
\begin{aligned}
\frac{dx}{dt} &= x\left(1-\frac{x}{k}\right) - \frac{xy}{1 + a(x+\xi) + b y + c(x+\xi)y}=x\Bigl(1-\frac{x}{k}\Bigr) - y F(x,y,\xi),\\
\frac{dy}{dt} &= \frac{\beta(x+\xi)y}{1 + a(x+\xi) + b y + c(x+\xi)y}  - d y=y\bigl(\beta G(x,y,\xi)-d\bigr),
\end{aligned}
\end{equation}

The model \eqref{eq:CM_model} describes the interaction between a prey population $x(t)$ and a predator population $y(t)$ in the presence of a constant external additional food supply where quantity of the additional food source is described as $\xi \geq 0$. The prey grows logistically with a carrying capacity $k$, and is subject to predation governed by a generalized Crowley-Martin functional response of the form $\frac{(x+\xi)y}{1 + a(x+\xi) + by + c(x+\xi)y}$, which accounts for both prey-dependent ($a$) and predator-dependent ($b$) saturation effects, as well as a mutual interference term scaled by $c$. The predator grows proportionally to the total prey consumed, with conversion efficiency $\beta > 0$, and dies at a natural mortality rate $d > 0$. The parameter $\xi \geq 0$ represents a refuge or supplementary food source available to the predator even in the absence of the dynamic prey population $x$; when $\xi = 0$, the model reduces to a standard Crowley-Martin predator-prey system. All parameters $k, a, b, c, \beta, d$ are assumed to be strictly positive, and we consider solutions with non-negative initial conditions $x(0) \geq 0 , y(0) \geq 0$.

\subsection{Existence of Interior Equilibrium point}
In this subsection, we study the existence and multiplicity of the interior equilibrium points for system \eqref{eq:CM_model}. The results help in anticipating the dynamics possible by the system.

Let $(x_{int},y_{int})$ be any positive interior equilibrium point thus satisfying $0<x_{int}<k$ and $y_{int}>0$.

Setting $\dot x=0$ gives
\[
x\left(
\left(1-\frac{x}{k}\right) - \frac{y}{1 + a(x+\xi) + b y + c(x+\xi)y}
\right)=0.
\]

For $x>0$, this yields
\begin{equation}
\label{eq:x-nullcline}
\left(1-\frac{x}{k}\right) - \frac{y}{1 + a(x+\xi) + b y + c(x+\xi)y}=0.
\end{equation}

Solving \eqref{eq:x-nullcline} for $y$ gives
\begin{equation}
\label{eq:y-of-x}
y =
\frac{(k-x)\left[1+a(x+\xi)\right]}
{k-(k-x)\left[b+c(x+\xi)\right]}:=y_{int}.
\end{equation}

Positivity of $y$ requires
\begin{equation}
\label{eq:y-positive}
b+c(x+\xi) <\frac{k}{(k-x)}.
\end{equation}

Setting $\dot y=0$ and assuming $y>0$ gives
\begin{equation}
\label{eq:y-nullcline}
\frac{\beta(x+\xi)}{1 + a(x+\xi) + b y + c(x+\xi)y}  - d =0.
\end{equation}

Equations \eqref{eq:y-of-x} and \eqref{eq:y-nullcline} define the interior equilibria as their intersections.

Substituting \eqref{eq:y-of-x} into \eqref{eq:y-nullcline} eliminates $y$ and yields
\begin{equation}
\label{eq:scalar}
\beta(x+\xi)\left[k-(k-x)\left(b+c(x+\xi)\right)\right]
=d k\left[1+a(x+\xi)\right].
\end{equation}

Equation \eqref{eq:scalar} is a cubic polynomial in $x$, which can be written as
\begin{equation}
\label{eq:cubic}
m(x,\xi)=C_3 x^3 + C_2 x^2 + C_1 x + C_0 = 0.
\end{equation}

Expanding \eqref{eq:scalar}, the coefficients are given explicitly by
\begin{equation}
\begin{aligned}
C_3 &= -\beta c, \quad C_2 = \beta c\left(k-2\xi\right)-\beta b, \\[6pt]
C_1 &= \beta bk+\beta c\left(2\xi k-\xi^2\right)-\beta k+d a k
-\beta b\xi, \quad C_0 = k\left[\beta \xi\left(b
+c \xi-1\right)
+d\left(1+a\xi\right)\right].
\end{aligned}
\end{equation}

Thus, the number of interior equilibrium points of system \eqref{eq:CM_model} is equal to the number of positive real roots of \eqref{eq:cubic} that also satisfy the positivity condition \eqref{eq:y-positive}.

Since \eqref{eq:cubic} is a cubic polynomial, the system may admit up to three interior equilibria. The exact number depends on the parameter values and is determined by the number of positive real roots of \eqref{eq:cubic}. In particular, strong nonlinear effects arising from predator interference ($c>0$) and prey refuge ($\xi>0$) allow the coexistence of three biologically feasible equilibrium points.

We now characterize conditions under which the cubic equation 
\begin{equation}
\label{eq:cubic-recall}
m(x,\xi) = 0,
\end{equation}
admits three positive real roots.

\begin{lemma}
\label{lem:three-roots}
Assume all parameters are positive and $\xi>0$.  
Equation \eqref{eq:cubic-recall} admits three distinct positive real roots if the following conditions hold:
\begin{enumerate}
\item[(i)] $C_3<0$ and $C_0>0$;
\item[(ii)] the discriminant $d$ of the cubic polynomial is positive;
\item[(iii)] the cubic has two distinct critical points $x_-<x_+$ satisfying
$x_->0,m(x_-,\xi)>0,m(x_+,\xi)<0$\\
where $m(x,\xi)=C_3x^3+C_2x^2+C_1x+C_0$.
\end{enumerate}
Under these conditions, equation \eqref{eq:cubic-recall} has exactly three positive real roots.
\end{lemma}



\begin{figure}[htp!]
    \centering
    \includegraphics[width=0.5\linewidth]{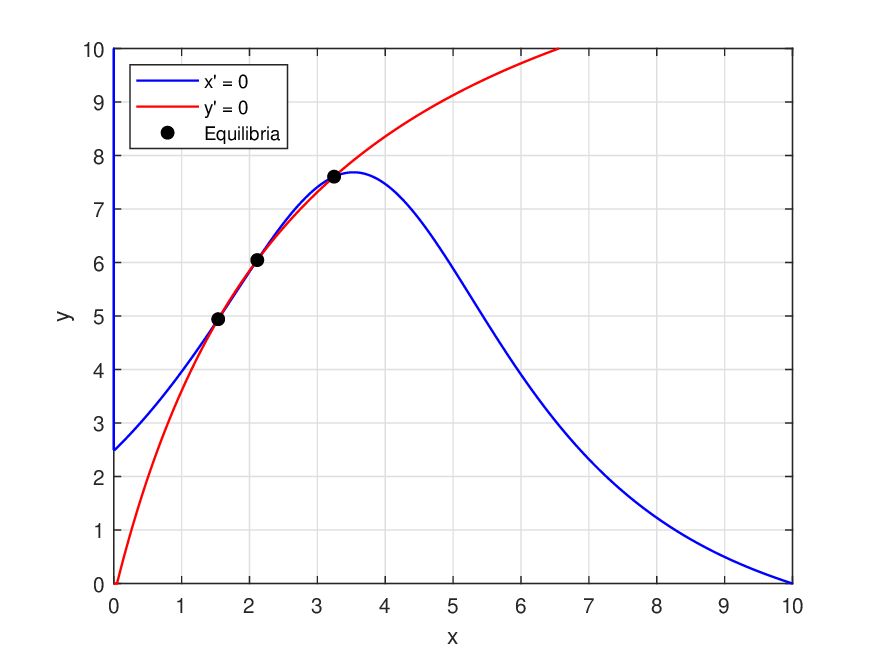}
    \caption{The parameters used are $k = 10, a = 0.3, b = 0.5, c = 0.2, \xi = 0.3, \beta = 0.635, d = 0.2.$ The figure shows the existence of three interior equilibrium points. }
    \label{fig:three_eq}
\end{figure}
\begin{figure}[htp!]
    \centering
    \begin{subfigure}[t]{0.32\textwidth}
        \centering
        \includegraphics[width = \textwidth]{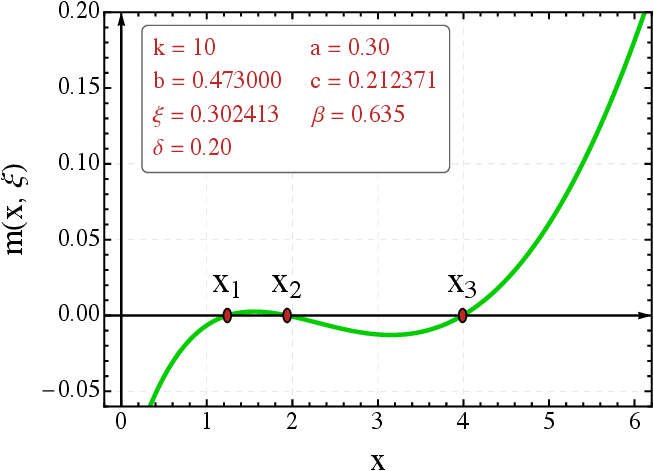}
        \caption{}
        \label{fig:singles}
    \end{subfigure}%
    ~ 
    \begin{subfigure}[t]{0.32\textwidth}
        \centering
        \includegraphics[width = \textwidth]{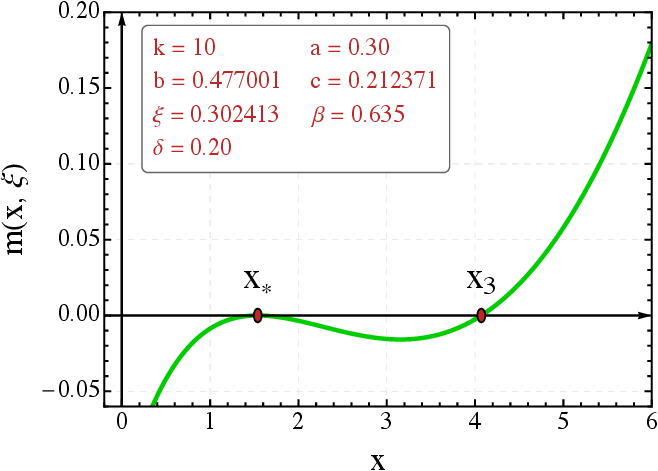}
        \caption{}
        \label{fig:double_one}
    \end{subfigure}%
    ~
    \begin{subfigure}[t]{0.32\textwidth}
        \centering
        \includegraphics[width = \textwidth]{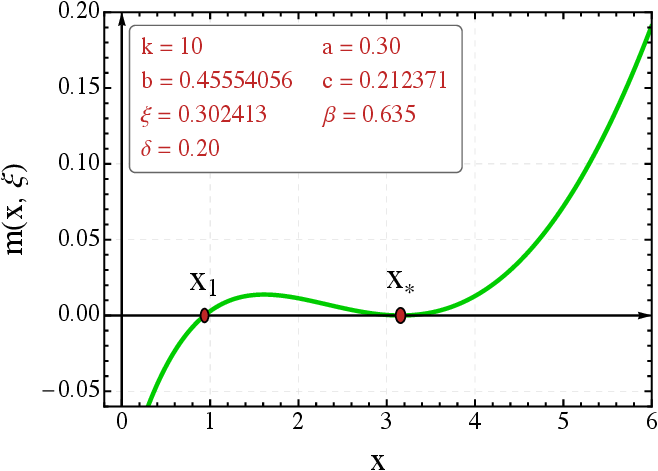}
        \caption{}
        \label{fig:one_double}
    \end{subfigure}\\
        \begin{subfigure}[t]{0.32\textwidth}
        \centering
        \includegraphics[width = \textwidth]{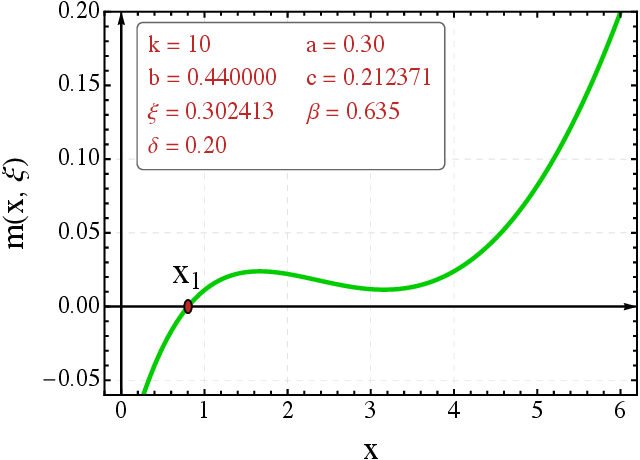}
        \caption{}
        \label{fig:single_one}
    \end{subfigure}%
    ~ 
    \begin{subfigure}[t]{0.32\textwidth}
        \centering
        \includegraphics[width = \textwidth]{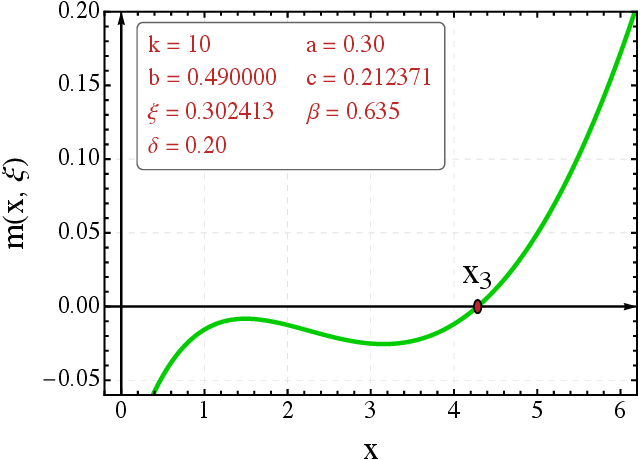}
        \caption{}
        \label{fig:single_three}
    \end{subfigure}%
    
    \caption{Representative profiles of the function $m(x,\xi)$, whose zeros determine the positive interior equilibria of system \eqref{eq:CM_model}. Panels (a)-(e) illustrate the transition from three distinct equilibria to one equilibrium through saddle-node bifurcations: (a) three simple positive roots; (b) one simple and one double root $(x_1=x_2=x_*)$; (c) one simple and one double root $(x_2=x_3=x_*)$; (d) a single positive root $x_1$; and (e) a single positive root $x_3$.}
    \label{fig:eq_config}
\end{figure}

\begin{remark}
The conditions of Lemma \ref{lem:three-roots} are facilitated by sufficiently large values of the interference parameter $c$ and the additional food parameter $\xi$. These parameters increase the nonlinearity of the functional response and allow the cubic equation \eqref{eq:cubic-recall} to exhibit the required sign changes and turning points. The existence of such result can be observed in Figure~\ref{fig:three_eq}, the nullclines show the existence of three interior equilibrium points. Figure~\ref{fig:eq_config} illustrates such equilibrium configurations and show how two positive roots may coalesce into a double root.
\end{remark}

The Jacobian matrix of system \eqref{eq:CM_model}, evaluated at an arbitrary positive equilibrium $E_{int}=(x_{int},y_{int})$ is given by
\begin{equation}
    J(x_{int},y_{int})=
\begin{pmatrix}
1-\dfrac{2x_{int}}{k}-y_{int}F_x(x_{int},y_{int},\xi) & -F(x_{int},y_{int},\xi)-y_{int}F_y(x_{int},y_{int},\xi)\\[8pt]
\beta y_{int}G_x(x_{int},y_{int},\xi) & \beta y_{int}G_y(x_{int},y_{int},\xi)
\end{pmatrix}.
\end{equation}
The trace and determinant for the Jacobian matrix at the positive equilibrium $E_{int}=(x_{int},y_{int})$ are given by
\begin{align*}
\operatorname{tr}(J(E_{int})) &= 1 - \frac{2x_{int}}{k} - y_{int} F_x(x_{int},y_{int},\xi) + \beta y_{int} G_y(x_{int},y_{int},\xi),\\
\det(J(E_{int})) &= \left(1-\frac{2x_{int}}{k}-y_{int} F_x(x_{int},y_{int},\xi)\right)\, (\beta y_{int} G_y(x_{int},y_{int},\xi)) \\
&\qquad+\beta y_{int} G_x(x_{int},y_{int},\xi)\big(F(x_{int},y_{int},\xi)+y_{int} F_y(x_{int},y_{int},\xi)\big).
\end{align*}

\section{Global bifurcations}
\label{gbs4}
\subsection{Bogdanov-Takens Bifurcation}
In this section, we analyze the occurrence of a Bogdanov-Takens (BT) bifurcation in system \eqref{eq:CM_model}. Such a bifurcation takes place when two positive equilibria coalesce at an interior equilibrium $E_*=(x_*,y_*)$, where the Jacobian matrix, $J(E_*)$, has a double zero eigenvalue associated with a single Jordan block.\\
For planar systems, this situation arises precisely when both the trace and the determinant of the Jacobian matrix, $J(E_*)$, are zero at $(x_*,y_*)$. Therefore, the necessary conditions for a BT bifurcation are
\[
\det(J(E_*)) = 0 \quad \text{and} \quad \operatorname{tr}(J(E_*)) = 0.
\]
To proceed, we first solve the equation $m(x_*,\xi)=0$ for the parameter $b$ which gives
\begin{equation}\label{eq:bstar}
    b=\frac{c x_* \beta (x_*+\xi)^2 - k\left(d + (x_*+\xi)\left(ad + \beta(-1 + c(x_*+\xi))\right)\right)}{(k - x_*)\beta(x_*+\xi)}.
\end{equation}
Next, differentiating $m(x_*,\xi)$ with respect to $x_*$ and substituting
the expression for $b$ from \eqref{eq:bstar}, we obtain
\begin{equation}\label{eq:mprime}
m'(x_*,\xi)=\frac{\phi(x_*,\xi)}{k (k-x_*)(x_*+\xi)\bigl(1+a(x_*+\xi)\bigr)},
\end{equation}
where
\begin{equation}
\begin{aligned}
\phi(x_*,\xi)=\;&
-c\beta x_*^{2}(x_*+\xi)^{2}
-k^{2}\bigl(c\beta (x_*+\xi)^{2}-d\bigr) +k\Bigl(
2c\beta x_*^{3}
+x_*^{2}(\beta-ad+4c\beta\xi)
-\xi(d-\beta\xi+ad\xi) \\
&\qquad\qquad\qquad\qquad\qquad\qquad\qquad\qquad\qquad\qquad\qquad\qquad\qquad
-2x_*(d+ad\xi-\beta\xi(1+c\xi))
\Bigr).
\end{aligned}
\end{equation}
Moreover, the determinant of the Jacobian matrix at the equilibrium $E_*$ can
be written as
\begin{equation}\label{eq:determinant}
    \det(J(E_*))=x_*\left(1-\frac{x_*}{k}\right)\frac{d\left(1+a(x_*+\xi)\right)m'(x_*,\xi)}{\beta\left(x_*+\xi\right)}
\end{equation}
Therefore,
\begin{equation}
    \det(J(E_*))=x_*\left(1-\frac{x_*}{k}\right)\frac{d\left(1+a(x_*+\xi)\right)m'(x_*,\xi)}{\beta\left(x_*+\xi\right)}=0\quad \iff m'(x_*,\xi)=0.
\end{equation}
Solving $m'(x_*,\xi)=0$ for $\xi$ yields the critical value
\begin{equation}\label{eq:xistar}
    \xi_*:=\frac{x_* \big(k (a - 2\beta + 2 a d) - 1 \big)-3 a x_*^{2}+ k d + \sqrt{x_* \Big(x_* (1 + a k - a x_*)^{2}+ 4 k (k - x_*) \beta- 2 k x_* (1 + a k - a x_*) d + k^{2} d^{2}\Big)}}{2 \big( k \beta + a (x_* - k d) \big)}
\end{equation}
Here, $\xi_*>0$ provided $x_*>0$, $a>0$, $\beta>0$ and one of the following conditions holds:
\begin{equation}
\begin{cases}
x_* < k \le 2x_*,
&
\left(-1 + \frac{2x_*}{k} + \frac{x_*\beta}{1 + a x_*}\right)
<
d
<
\dfrac{ax_* + k\beta}{ak},
\\[10pt]

k > 2x_*,
&
\begin{cases}
0 < \beta \le
\frac{(k - 2x_*)(1 + ax_*)}{kx_*},
&
0 < d <
\dfrac{ax_* + k\beta}{ak},
\\[10pt]

\beta >
\frac{(k - 2x_*)(1 + ax_*)}{kx_*},
&
\left(-1 + \frac{2x_*}{k} + \frac{x_*\beta}{1 + a x_*}\right)
<
d
<
\dfrac{ax_* + k\beta}{ak}.
\end{cases}
\end{cases}
\end{equation}
The trace of the Jacobian matrix evaluated at the equilibrium $E_*=(x_*,y_*)$
is given by
\begin{equation}
\operatorname{tr}(J(E_*))=\frac{
\begin{aligned}
& c \beta x_*^{3}(x_*+\xi) - k x_* \Big(
      2 c \beta x_*^{2}
      + \beta \xi
      + x_*(\beta + ad + 2 c \beta \xi)
    \Big)\\
& + k^{2} \Big(
      c \beta x_* (x_*+\xi)
      + d \big(
          - x_*\beta
          + d
          - \beta \xi
          + a(x_* + x_*d + d \xi)
        \big)
    \Big)
\end{aligned}
}{
k^{2}\beta (x_*+\xi)
}
\end{equation}
Setting $\operatorname{tr}(J(E_*))=0$ and solving for $c$ gives the critical value
\begin{equation}\label{eq:cstar}
    c=\frac{k \left(- a k x_* d (1+d) + x_*^{2}(\beta + ad) + x_* \beta (kd + \xi_*) - k d (d - \beta \xi_* + a d \xi_*)\right)}{(k - x_*)^{2} \, x_* \beta (x_* + \xi_*)}:=c_*
\end{equation}
Define
\begin{equation}
\begin{aligned}
\theta(x_*)=& (k-x_*)(x_*+kd)^2
\sqrt{
\frac{
x_* d^2 (a(k-x_*)x_*+kd)^2
\left((1+a(k-x_*))^2 x_*+4ak(k-x_*)d\right)
}{
(k-x_*)^2 (x_*+kd)^4
}
}\\
&+d \Big(
k x_* d - a^2 (k-x_*)^2 x_*^2
+ a (k-x_*) (x_*^2 + k x_* d + 2k^2 d^2)
\Big)
\end{aligned}
\end{equation}
From \eqref{eq:cstar}, the quantity $c_*>0$ provided $x_*>0$, $k>x_*$, $a>0$, and one of the following conditions holds:
\begin{equation}
\begin{cases}
0<d \le
\dfrac{x_*}{2k}
+
\dfrac{1}{2}\sqrt{\dfrac{(1 + 4a(k - x_*))\,x_*^{2}}{k^{2}}},
&
\beta >
\dfrac{\theta(x_*)}
{2 (k-x_*)(x_*+kd)^2},
\\[10pt]

d >
\dfrac{x_*}{2k}
+
\dfrac{1}{2}\sqrt{\dfrac{(1 + 4a(k - x_*))\,x_*^{2}}{k^{2}}},
&
\begin{cases}
0<\beta<
\dfrac{\theta(x_*)}
{2 (k-x_*)(x_*+kd)^2}, \\[8pt]

\beta>
\dfrac{\theta(x_*)}
{2 (k-x_*)(x_*+kd)^2}.
\end{cases}
\end{cases}
\end{equation}
One can rewrite system \eqref{eq:CM_model} in the following form
\begin{equation}\label{eq:CM_model1}
\begin{aligned}
\frac{dx}{dt} &= x\left(1-\frac{x}{k}\right) - \frac{xy}{1 + a(x+\xi) + b y + c(x+\xi)y} = p(x,y,\xi),\\
\frac{dy}{dt} &= \frac{\beta(x+\xi)y}{1 + a(x+\xi) + b y + c(x+\xi)y} - d y = q(x,y,\xi),
\end{aligned}
\end{equation}
Let $(c,\xi)=(c_*,\xi_*)$ be the bifurcation parameters and $E_*=(x_*,y_*)$ be the corresponding interior equilibrium. To derive the normal form for the system \eqref{eq:CM_model1} in the small neighborhood of $E_*$, we first translate the equilibrium to the origin using the affine transformation $u_1=x-x_*$ and $u_2=y-y_*$ which gives the system of the form
\begin{equation}\label{eq:transformation1}
\begin{aligned}
\dot{U} &= JU+\frac{1}{2}\begin{bmatrix}
    U^{\top} A U \\
    U^{\top} B U
\end{bmatrix}
+O(|U|^{3}),\\
\end{aligned}
\end{equation}
where $O(|U|^{3})$ is $C^\infty$ in all variables with respect to $U=col(u_1,u_2)$; $J$, $A$, $B$ are matrices defined as
\[
\begin{aligned}
J &=
\begin{bmatrix}
\dfrac{\partial p}{\partial x} &
\dfrac{\partial p}{\partial y} \\[2mm]
\dfrac{\partial q}{\partial x} &
\dfrac{\partial q}{\partial y}
\end{bmatrix}_{(E_*,\,c_*,\,\xi_*)}
=
\begin{bmatrix}
J_{11} & J_{12} \\
J_{21} & J_{22}
\end{bmatrix}, \\[6pt]
A &=
\begin{bmatrix}
\dfrac{\partial^2 p}{\partial x^2} &
\dfrac{\partial^2 p}{\partial x \partial y} \\[2mm]
\dfrac{\partial^2 p}{\partial y \partial x} &
\dfrac{\partial^2 p}{\partial y^2}
\end{bmatrix}_{(E_*,\,c_*,\,\xi_*)}
=
\begin{bmatrix}
a_{11} & a_{12} \\
a_{21} & a_{22}
\end{bmatrix}, \\[6pt]
B &=
\begin{bmatrix}
\dfrac{\partial^2 q}{\partial x^2} &
\dfrac{\partial^2 q}{\partial x \partial y} \\[2mm]
\dfrac{\partial^2 q}{\partial y \partial x} &
\dfrac{\partial^2 q}{\partial y^2}
\end{bmatrix}_{(E_*,\,c_*,\,\xi_*)}
=
\begin{bmatrix}
b_{11} & b_{12} \\
b_{21} & b_{22}
\end{bmatrix}.
\end{aligned}
\]
These matrices satisfy
\[
\begin{aligned}
J_{11} &> 0, \qquad
J_{12} < 0, \qquad
J_{21} = -\frac{J_{11}^2}{J_{12}} > 0, \qquad
J_{22} = -J_{11} < 0, \\[4pt]
a_{22} &> 0, \qquad a_{21}=a_{12}, \qquad b_{11} < 0, \qquad b_{22}>0, \qquad b_{21}=b_{12}.
\end{aligned}
\]
Since $\operatorname{tr}(J)=\det(J)=0$ and $J \neq 0$, the matrix $J$ has a double zero eigenvalue with geometric multiplicity one. 
Hence $J$ is not diagonalizable and is similar to the Jordan block
\[
M =
\begin{bmatrix}
0 & 1 \\
0 & 0
\end{bmatrix}.
\]
Therefore, there exists a non-singular matrix $L$ such that
\begin{equation}\label{eq:V_system1}
L^{-1} J L = 
\begin{bmatrix}
0 & 1 \\
0 & 0
\end{bmatrix}, \qquad
L:=\begin{bmatrix}
1 & 0\\[1mm]
J_{11} & J_{12}
\end{bmatrix}.
\end{equation}
Introduce the linear change of variables
\begin{equation}\label{eq:V_def}
V=L\,U,
\qquad\text{so that}\qquad
U=L^{-1}V,\qquad \dot V=L\dot U.
\end{equation}
Substituting \eqref{eq:V_def} into \eqref{eq:transformation1} yields
\begin{align}
\dot V
&=
LJ(L^{-1}V)
+L
\begin{bmatrix}
\langle (L^{-1})^{T}A(L^{-1}V),\,V\rangle\\[1mm]
\langle (L^{-1})^{T}B(L^{-1}V),\,V\rangle
\end{bmatrix}
+\,O(|V|^3).\label{eq:transformation2}
\end{align}
Consequently, \eqref{eq:transformation2} can be written in abstract form as
\begin{equation}\label{eq:V_system}
\dot V = M V + NV + O(|V|^3),
\qquad
N:=\begin{bmatrix}
\langle (L^{-1})^{T}A(L^{-1}V),\,V\rangle\\[1mm]
\langle (L^{-1})^{T}B(L^{-1}V),\,V\rangle
\end{bmatrix}
\end{equation}
In expanded form, system \eqref{eq:V_system} becomes
\begin{equation}\label{eq:V_expanded}
\begin{pmatrix}
\dot v_1 \\
\dot v_2
\end{pmatrix}
=
\begin{pmatrix}
v_2 \\
0
\end{pmatrix}
+
\begin{pmatrix}
\left(a_{11} + \frac{a_{22}J_{11}^{2}}{J_{12}^{2}} - \frac{a_{12} J_{11} }{J_{12}}\right) v_1^{2} + \left(\frac{\left( a_{12}J_{12} - 2a_{22} J_{11}\right)}{J_{12}^{2}}\right) v_1 v_2
+ \frac{a_{22}}{J_{12}^{2}} v_2^{2}
\\[4mm]
\mu_1 v_1^{2} +\bar \mu_1 v_1 v_2+\left(\frac{a_{22} J_{11}+b_{22} J_{12}}{J_{12}^{2}}\right) v_2^{2}
\end{pmatrix},
\end{equation}
where
\begin{equation}
\begin{aligned}
\mu_1&=a_{11} J_{11}-b_{12} J_{11} +b_{11}J_{12} - \frac{a_{12} J_{11}^{2}}{J_{12}}+\frac{b_{22} J_{11}^{2}}{J_{12}}+\frac{a_{22} J_{11}^{3}}{J_{12}^{2}},\quad
\bar \mu_1=b_{12}-\frac{2a_{22} J_{11}^{2}}{J_{12}^{2}}+\frac{a_{12} J_{11}}{J_{12}} -\frac{2 b_{22} J_{11}}{J_{12}}.
\end{aligned}
\end{equation}
Then, by applying the following lemma, and using the normal form theory \cite{chow1994normal, chow2012methods}, system \eqref{eq:V_expanded}
can be simplified to its normal form.
\begin{lemma}\label{lem:perko_result}
\cite{perko2013differential}
Any system of the form
\begin{equation}
\begin{aligned}
\dot{x} &= y + a_1 x^2 + a_2 xy + a_3 y^2 + O(|(x,y)|^3), \\
\dot{y} &= b_1 x^2 + b_2 xy + b_3 y^2 + O(|(x,y)|^3),
\end{aligned}
\end{equation}
is locally equivalent to the system
\begin{equation}
\begin{aligned}
\dot{x} &= y + O(|(x,y)|^3), \\
\dot{y} &= b_1 x^2 + (b_2 + 2a_1)xy + O(|(x,y)|^3).
\end{aligned}
\end{equation}
\end{lemma}
Applying Lemma \ref{lem:perko_result} to system
\eqref{eq:V_expanded}, we obtain the normal form
\begin{equation}\label{eq:transformation3}
\begin{pmatrix}
\dot v_1 \\
\dot v_2
\end{pmatrix}
=
\begin{pmatrix}
v_2 \\
0
\end{pmatrix}
+
\begin{pmatrix}
0 \\
\mu_1 v_1^2 + \mu_2 v_1 v_2
\end{pmatrix}
+ O(|V|^3),
\end{equation}
where
\begin{equation}
\mu_2
=
\left(
2a_{11} + b_{12}
-
\frac{(a_{12}+2b_{22})J_{11}}{J_{12}}
\right).
\end{equation}
The condition $\mu_1\mu_2 \neq 0$ provides the non-degeneracy condition ensuring that 
$E_*=(x_*,y_*)$ is a cusp singularity of codimension two.

\begin{example}\label{ex:one}
Consider the parameter set
\[
k = 10, \quad a = 0.3, \quad b = 0.47701, \quad c_* = 0.212371, \quad
\xi_* = 0.302413, \quad \beta = 0.635, \quad d = 0.2.
\]
For these parameter values, the system admits the interior equilibrium
\[
E_* = (x_*,y_*) = (1.5391,\,4.94693).
\]
Evaluating the coefficients at this equilibrium gives
\[
\mu_1 = 0.00760435, \qquad
\mu_2 = -0.0226241,
\]
and hence
\[
\mu_1\mu_2 = -0.000172041 \neq 0.
\]
Therefore, the non-degeneracy condition is satisfied and the equilibrium
$E_*$ is a cusp singularity of codimension two.
\end{example}
For the bifurcation parameters $(c,\xi)=(c_*,\xi_*)$, we now construct a universal unfolding of the codimension-$2$ cusp singularity in a neighborhood
of $(c_*,\xi_*)$. To this end, we introduce small perturbations of the
parameters by setting
\begin{equation}
    c=c_*+\varepsilon_1, \qquad \xi=\xi_*+\varepsilon_2
\end{equation}
in system \eqref{eq:CM_model}, where $\varepsilon_1$ and $\varepsilon_2$ are sufficiently small parameters. Then the perturbed system becomes
\begin{equation}\label{eq:Perturbed_CM_model}
\begin{aligned}
\frac{dx}{dt} &= x\left(1-\frac{x}{k}\right) - \frac{xy}{1 + a(x+\xi_*+\varepsilon_2) + b y + (c_*+\varepsilon_1)(x+\xi_*+\varepsilon_2)y},\\
\frac{dy}{dt} &= \frac{\beta(x+\xi_*+\varepsilon_2)y}{1 + a(x+\xi_*+\varepsilon_2) + b y + (c_*+\varepsilon_1)(x+\xi_*+\varepsilon_2)y} - d y,
\end{aligned}
\end{equation}
\begin{theorem}\label{thm:BT_unfolding}
In a neighborhood of $(x,y,\varepsilon_1,\varepsilon_2)=(0,0,0,0)$, system
\eqref{eq:Perturbed_CM_model} is locally topologically equivalent to
\begin{equation}\label{eq:NF}
\left\{
\begin{aligned}
\dot{x} &= y,\\
\dot{y} &= \eta_1 + \eta_2 y + x^2 \pm xy
+ R(x,y,\varepsilon),
\end{aligned}
\right.
\end{equation}
where $\pm=sign\left(\frac{\mu_2}{\sqrt{\mu_1}}\right)$, $R(x,y,\varepsilon)$ is a power series in $(x,y)$ consisting of terms of the form $x^i y^j$ with $i+j\geq 3$, whose coefficients depend smoothly on
$\varepsilon=(\varepsilon_1,\varepsilon_2)$, and $\eta_1,\eta_2$ are smooth
functions of $(\varepsilon_1,\varepsilon_2)$ satisfying
\begin{equation}
\left|
\frac{\partial(\eta_1,\eta_2)}
{\partial(\varepsilon_1,\varepsilon_2)}
\right|_{\varepsilon=0}
\neq 0.
\end{equation}
\end{theorem}
\begin{proof}
We first translate the equilibrium $E_*=(x_*,y_*)$ of system \eqref{eq:Perturbed_CM_model} to the origin by the affine change of variables $(x_1,y_1)=(x-x_*,y-y_*)$. Expanding the resulting system in a Taylor series about $(x_1,y_1)=(0,0)$ up to third order, we obtain
\begin{equation} 
\left\{\begin{array}{l}\label{eq:unfolding_system1}
\displaystyle \dot{x_1}=[d_{00} + d_{10}x_1 + d_{20}x_1^2 ] + y_1[d_{01} + d_{11}x_1 + d_{21}x_1^2] + d_{02}y_1^2+O(x_1^3,|(x_1,y_1)|^4),\\
\displaystyle \dot{y_1}=[e_{00} + e_{10}x_1 + e_{20}x_1^2] + y_1[e_{01}+ e_{11}x_1 + e_{21}x_1^2]  + e_{02}y_1^2 + O(x_1^3,|(x_1,y_1)|^4)
\end{array}\right.
\end{equation}
where
\begin{align*}
d_{00} &= O(\varepsilon), \quad
d_{10} = J_{11}+O(\varepsilon), \quad d_{20} = a_{11}+O(\varepsilon), \quad d_{01} =J_{12}+O(\varepsilon), \quad d_{11} = 2a_{12}+O(\varepsilon), \quad d_{02}=a_{22}+O(\varepsilon),\\[2ex]
e_{10} &= -\frac{J_{11}^2}{J_{12}}+O(\varepsilon), \quad e_{20} = b_{11}+O(\varepsilon), \quad e_{01} =-J_{11}+O(\varepsilon), \quad e_{11} = 2b_{12}+O(\varepsilon), \quad e_{02}=b_{22}+O(\varepsilon),\\[2ex]
d_{21} &=
\frac{
\begin{aligned}
& a + 2a^{2}\xi_* + a^{3}\xi_*^{2}
+ 2c_* y_* (1 + a\xi_*)^{2} + x_* (a + c_* y_*)
\left(a + 2ab y_* - c_* y_* + a^{2}\xi_* + ac_* y_* \xi_* \right) \\
& - y_*^{2}(b + c_*\xi_*)
\left(-2c_* + a(b - c_*\xi_*)\right)
\end{aligned}
}{
\left(1 + b y_* + (a + c_* y_*)(x_*+\xi_*)\right)^{4}
}
+ O(\varepsilon), \\
e_{21} &= \frac{\beta \left(c_* y_* \left(-2 - 2 b y_* + c_* y_* (x_* + \xi_*)\right)+ a \left(b y_*^{2} \left(b - 2 c_* (x_* + \xi_*)\right)-1\right)- a^{2} (1 + 2 b y_*) (x_* + \xi_*)\right)
}{\left(1 + b y_* + (a + c_* y_*) (x_* + \xi_*)\right)^{4}}+O(\varepsilon),\\[2ex]
\end{align*}
\medskip
\noindent
\emph{Step 1.} Applying the following two transformations successively 
\begin{equation}\label{eq:t1}
    \begin{aligned}
    x_1&=x_1-\frac{d_{02}}{3d_{10}}y_1, \qquad y_1=y_1;\\
    x_2&=x_1, \qquad y_2=\dot{x_1},
\end{aligned}
\end{equation}
Then the system \eqref{eq:unfolding_system1} reduces to
\begin{equation} 
\left\{\begin{array}{l}\label{eq:unfolding_system3}
\displaystyle \dot{x_2}=y_2,\\
\displaystyle \dot{y_2}=[h_{00} + h_{10}x_2 + h_{20}x_2^2] + y_2[h_{01}+ h_{11}x_2]  + h_{02}y_2^2 + O(|(x_2,y_2)|^3)
\end{array}\right.
\end{equation}
where
\begin{align*}
h_{00}(0) &= h_{10}(0)=0, \quad h_{20}(0) = - d_{20} e_{01} + d_{11} e_{10} + \frac{2 d_{02} e_{10}^{2}}{3 d_{10}} + \frac{3 d_{10}^{2} e_{02} - d_{02} d_{10} e_{10}}{3 d_{01}} - d_{10} e_{11} + d_{01} e_{20}, \\ h_{01}(0)& =d_{10}+e_{01}, \quad
h_{11}(0) = 2 d_{20} - \frac{d_{10}\left(d_{11} + 2 e_{02}\right)}{d_{01}} + e_{11}, \quad h_{02}(0)=\frac{3d_{10}(d_{11}+e_{02})+d_{02}e_{10}}{3d_{01}d_{10}},\\[2ex]
\end{align*}
\medskip
\noindent
\emph{Step 2.} To remove $y_2^2$, we make use of the near-identity transformation
\begin{equation}\label{eq:t3}
    \begin{aligned}
    x_3&=x_2+\frac{h_{02}}{2}x_2^2,\\
    y_3&=y_2+h_{02}x_2y_2,\\
\end{aligned}
\end{equation}
which further reduces \eqref{eq:unfolding_system3} to 
\begin{equation} 
\left\{\begin{array}{l}\label{eq:unfolding_system4}
\displaystyle \dot{x_3}=y_3,\\
\displaystyle \dot{y_3}=[i_{00} + i_{10}x_3 + i_{20}x_3^2] + y_3[i_{01}+ i_{11}x_3] + O(|(x_3,y_3)|^3)
\end{array}\right.
\end{equation}
where
\begin{align*}
i_{00} &= h_{00}, \quad i_{10}=h_{10}, \quad i_{20} =h_{20} + h_{00} h_{02}^{2} - \frac{h_{02} h_{10}}{2}, \quad i_{01} =h_{01}, \quad
i_{11} = h_{11},\\[2ex]
\end{align*}
\medskip
\noindent
\emph{Step 3.} Since $i_{20}=\mu_1+O(\varepsilon)\neq0$ for sufficiently small $\varepsilon$, we make the following two transformations successively
\begin{equation}
    \begin{aligned}
    x_3&=x_4-\frac{i_{10}}{2i_{20}}, \quad y_3=y_4;\\
    x_4 &=x, \quad y_4=\sqrt{i_{20}}y, \quad t=\dfrac{1}{\sqrt{i_{20}}}\tau,
\end{aligned}
\end{equation}
which produces the following system
\begin{equation} 
\left\{\begin{array}{l}\label{eq:unfolding_system5}
\displaystyle \dot{x}=y,\\
\displaystyle \dot{y}=\eta_1+\eta_2y+x^2+\frac{\mu_2}{\sqrt{\mu_1}}xy + R(x,y,\varepsilon)
\end{array}\right.
\end{equation}
where
\[
\eta_1=\frac{i_{00}}{i_{20}}-\frac{i_{10}^2}{4i_{20}^2},
\qquad
\eta_2=\frac{2i_{01}i_{20}-i_{10}i_{11}}{2i_{20}^{3/2}},
\]
and $R(x,y,\varepsilon)$ is a power series in $(x,y)$ containing only terms of
the form $x^i y^j$ with $i+j\ge 3$, whose coefficients depend smoothly on
$\varepsilon$.

Therefore, by the theorems in \cite{bogdanov1976bifurcations,bogdanov1975versal,takens2001forced}, the system \eqref{eq:unfolding_system5} is topologically equivalent to 
\begin{equation} 
\left\{\begin{array}{l}\label{eq:unfolding_system6}
\displaystyle \dot{x}=y,\\
\displaystyle \dot{y}=\eta_1+\eta_2y+x^2 \pm xy + R(x,y,\varepsilon)
\end{array}\right.
\end{equation}
where $\pm=sign\left(\frac{\mu_2}{\sqrt{\mu_1}}\right)$.\\
The non-degeneracy condition
\begin{equation}
\left|
\frac{\partial(\eta_1,\eta_2)}
{\partial(\varepsilon_1,\varepsilon_2)}
\right|_{\varepsilon=0}
\neq 0.
\end{equation}
then guarantees that \eqref{eq:unfolding_system6} is a universal unfolding of the codimension-$2$ cusp singularity. This completes the proof.
\end{proof}
\begin{example}
Consider the perturbed system \eqref{eq:Perturbed_CM_model} at the
Bogdanov-Takens point $(c_*,\xi_*)=(0.212371,\,0.302415)$. For the same parameter values and the corresponding interior equilibrium as in Example~\ref{ex:one}, then the system \eqref{eq:Perturbed_CM_model} takes the form
\begin{equation}\label{eq:Perturbed_CM_model_ex}
\begin{aligned}
\frac{dx}{dt} &= x\left(1-\frac{x}{10}\right) - \frac{xy}{1 + 0.3(x+\xi_*+\varepsilon_2) + 0.47701 y + (c_*+\varepsilon_1)(x+\xi_*+\varepsilon_2)y},\\[1mm]
\frac{dy}{dt} &= \frac{0.635(x+\xi_*+\varepsilon_2)y}{1 + 0.3(x+\xi_*+\varepsilon_2) + 0.47701 y + (c_*+\varepsilon_1)(x+\xi_*+\varepsilon_2)y} - 0.2 y,
\end{aligned}
\end{equation}
\end{example}
Following the transformations described in the proof of
Theorem~\ref{thm:BT_unfolding}, system \eqref{eq:Perturbed_CM_model_ex} is reduced to its normal form. A direct computation gives
\begin{equation}
\left|
\frac{\partial(\eta_1,\eta_2)}
{\partial(\varepsilon_1,\varepsilon_2)}
\right|_{\varepsilon=0}
=
\begin{vmatrix}
53.3636 & 2.97311\\
6.35569 & -0.788881
\end{vmatrix}
=
-60.99937 \neq 0.
\end{equation}
Hence the non-degeneracy condition is satisfied, and the obtained normal form is
indeed a universal unfolding of the codimension-$2$ cusp singularity at $(c_*,\xi_*)=(0.212371,\,0.302415)$.

\begin{figure}[htp!]
    \centering
    \begin{subfigure}[t]{0.32\textwidth}
        \centering
        \includegraphics[width=\textwidth]{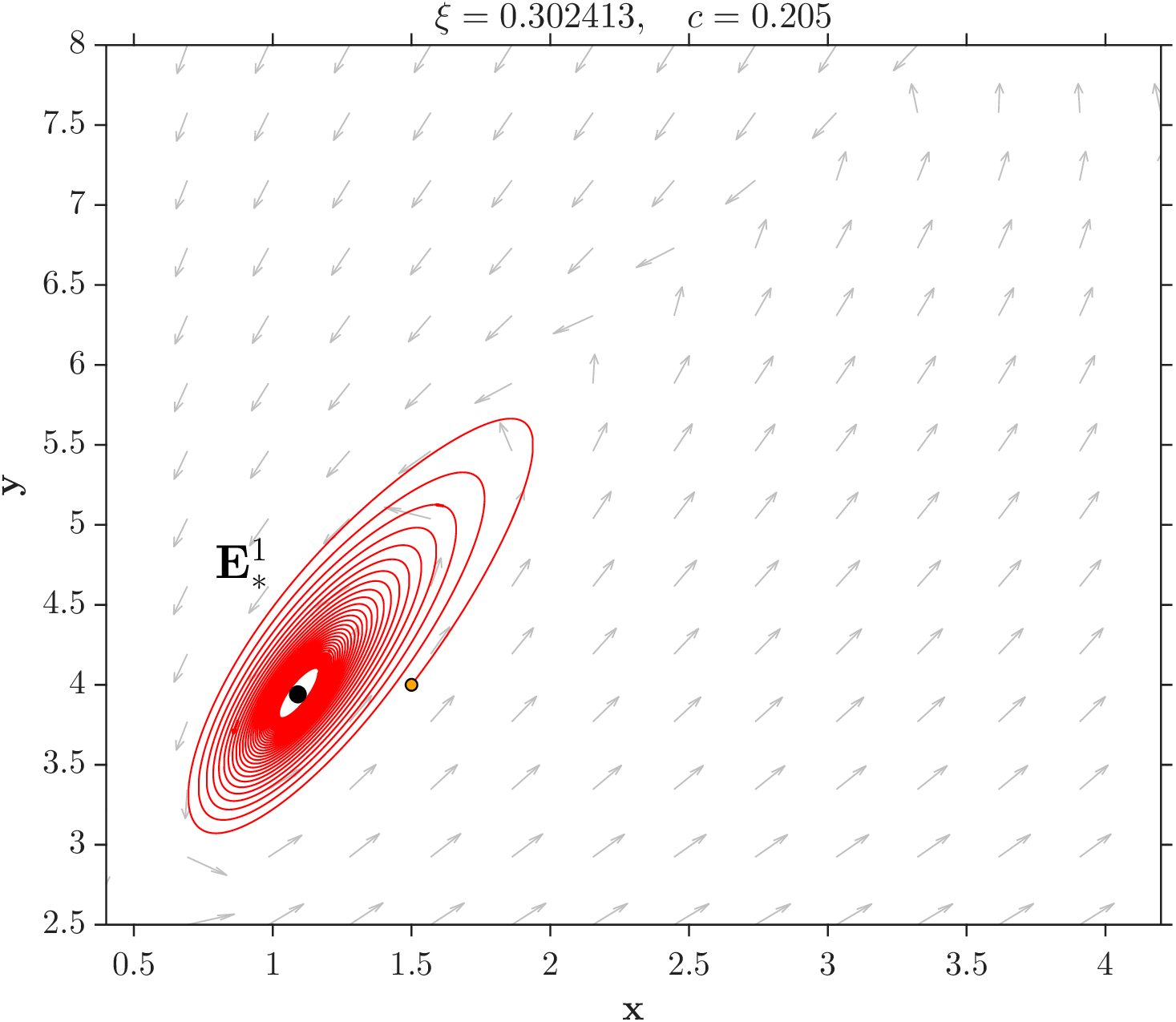}
        \caption{}
        \label{fig:stable_focus}
    \end{subfigure}%
    ~ 
    \begin{subfigure}[t]{0.32\textwidth}
        \centering
        \includegraphics[width =\textwidth]{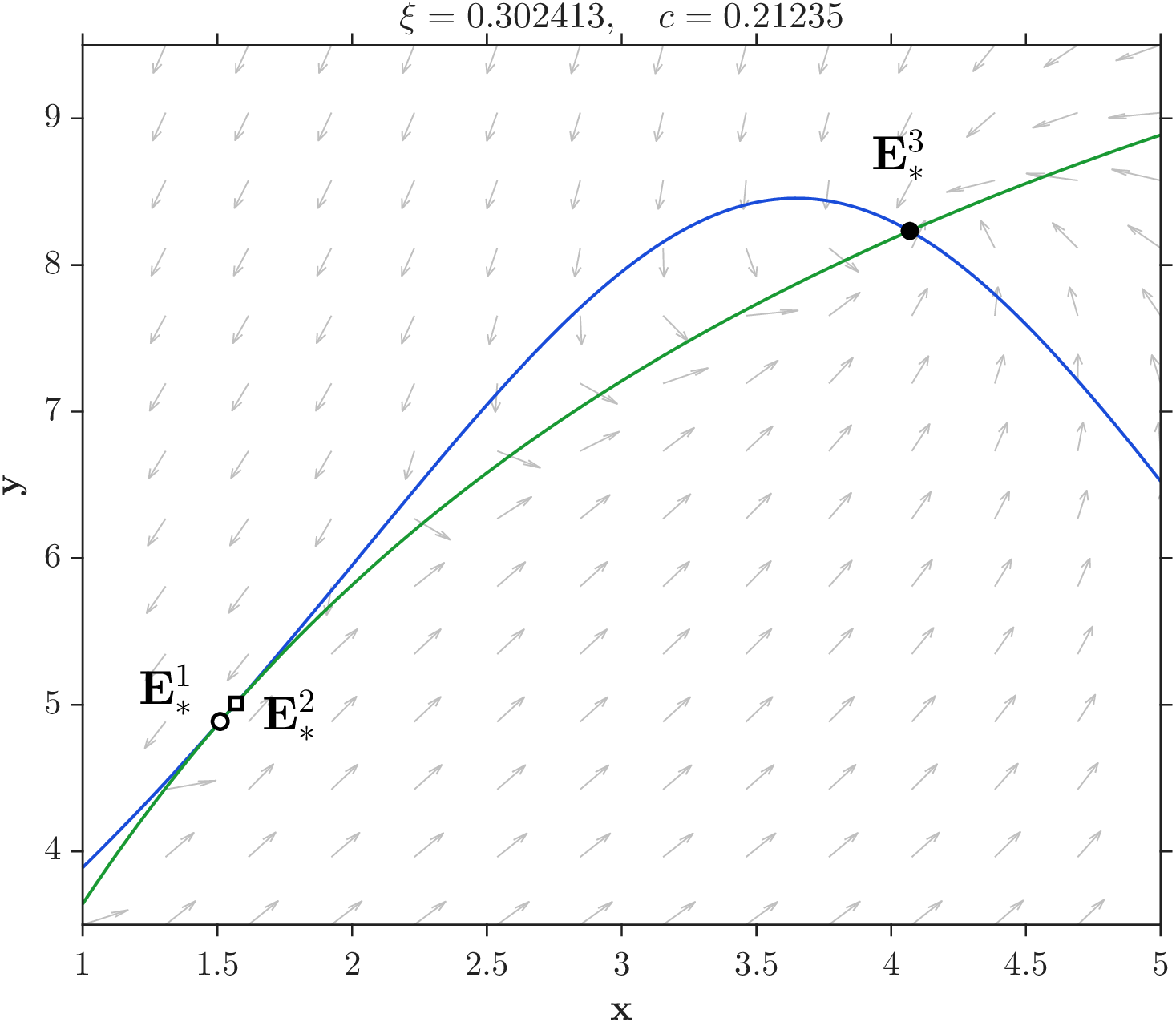}
        \caption{}
        \label{fig:before_SN}
    \end{subfigure}%
    ~
    \begin{subfigure}[t]{0.32\textwidth}
        \centering
        \includegraphics[width =\textwidth]{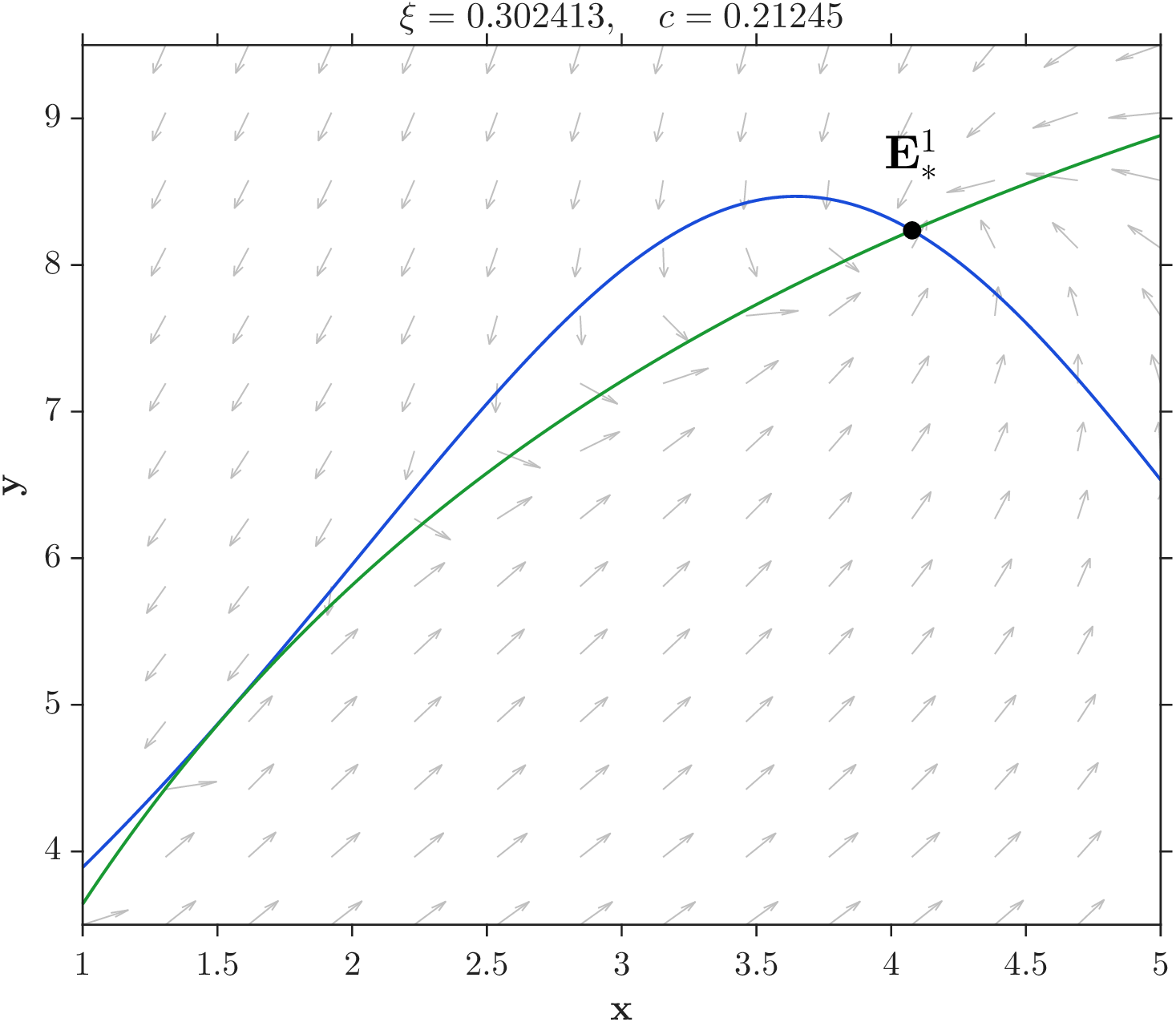}
        \caption{}
        \label{fig:after_SN}
    \end{subfigure}\\
    \begin{subfigure}[t]{0.32\textwidth}
        \centering
        \includegraphics[width =\textwidth]{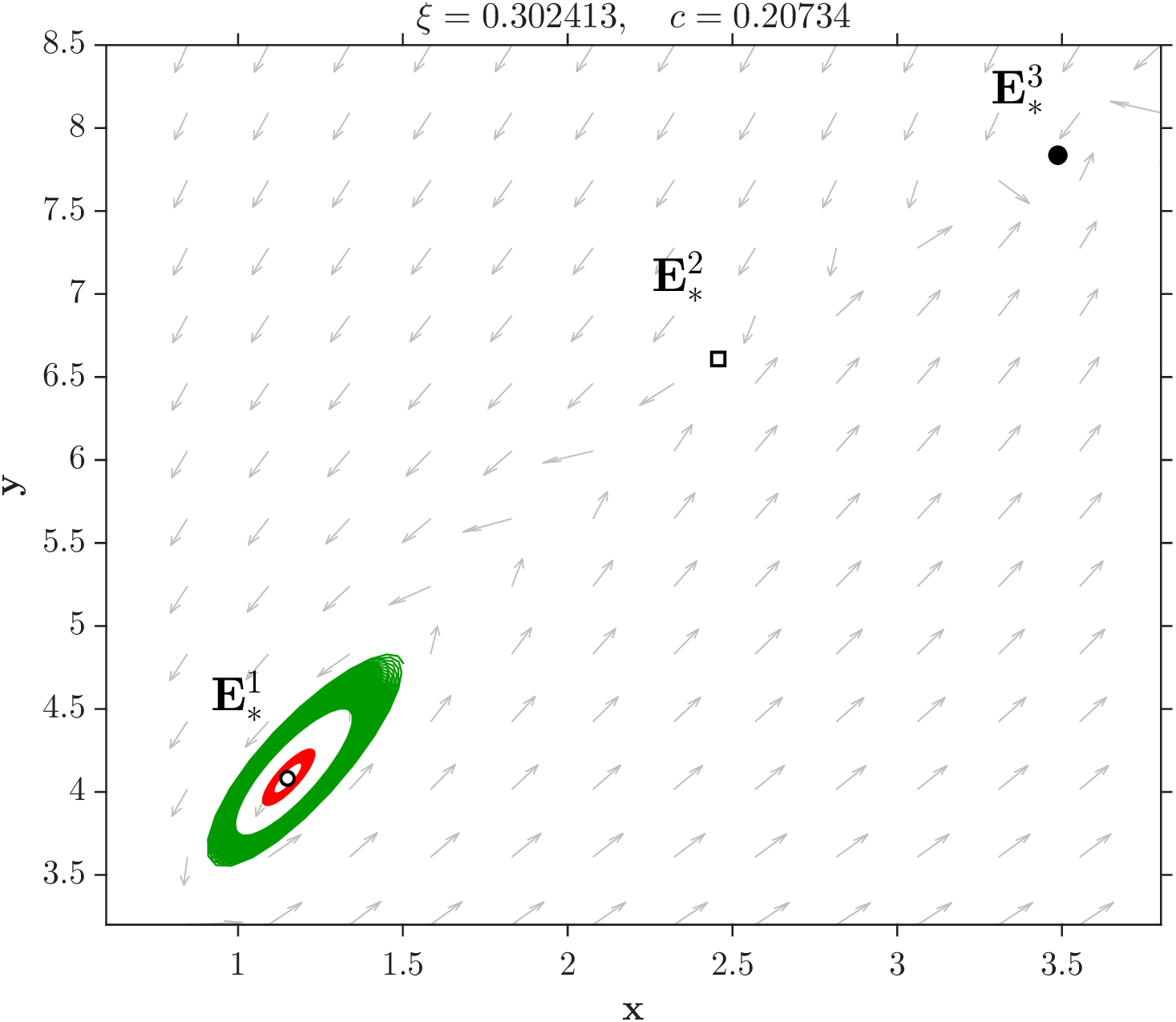}
        \caption{}
        \label{fig:Stable_LC}
    \end{subfigure}%
    ~
        \begin{subfigure}[t]{0.32\textwidth}
        \centering
        \includegraphics[width =\textwidth]{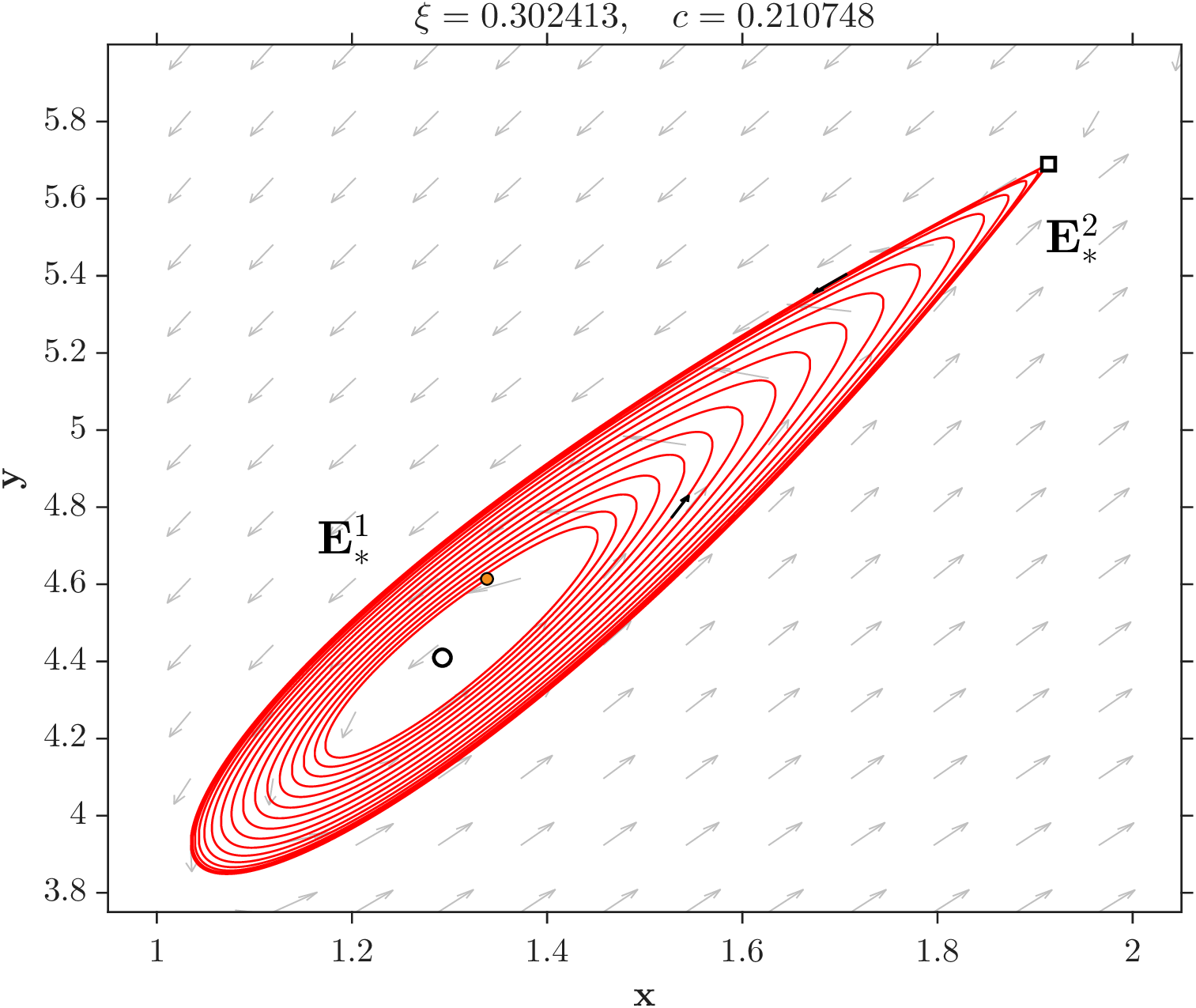}
        \caption{}
        \label{fig:homo_loop}
    \end{subfigure}%

    \caption{
    Phase portraits of system \eqref{eq:CM_model} for selected parameter values in a neighborhood of the Bogdanov-Takens point. Here, filled circles represent stable equilibria, open circles represent unstable equilibria, and open squares represent saddle equilibria.
    (a) Stable focus interior equilibrium.
    (b) Phase portrait before the saddle-node transition.
    (c) Phase portrait immediately after the saddle-node bifurcation, where the lower pair of equilibria has disappeared.
    (d) Existence of a homoclinic loop containing an unstable focus.
    (e) Stable limit cycle born through a supercritical Hopf bifurcation, surrounding the unstable interior equilibrium.
    }
    \label{fig:phase_portraits_CM}
\end{figure}

Figure~\ref{fig:phase_portraits_CM} illustrates some representative phase portraits arising in a neighborhood of the Bogdanov-Takens bifurcation point. In Figure~\ref{fig:stable_focus}, the system possesses a locally asymptotically stable equilibrium which is a focus. As the bifurcation parameters are varied, we see the transition from the existence of three interior equilibria in Figure~\ref{fig:before_SN} to the disappearance of a pair of equilibria due to saddle-node bifurcation in Figure~\ref{fig:after_SN}. The unfolding of the BT point also gives rise to the global and oscillatory dynamics. In Figure~\ref{fig:Stable_LC}, trajectories near the unstable equilibrium point spiral outward (red) while the farther away trajectory spirals inward (green), owing to the emergence of a stable periodic orbit generated through a supercritical Hopf bifurcation. Further, in Figure~\ref{fig:homo_loop}, the stable and unstable manifolds of the saddle equilibrium form a homoclinic loop enclosing an unstable focus. These different phase portraits demonstrate how BT point acts as an organzing center for saddle-node, Hopf, and homoclinic bifurcations in system \eqref{eq:CM_model}. The figures provide evidence for the existence of homoclinic orbit.

\begin{figure}[htp!]
    \centering
    \begin{subfigure}[b]{0.45\textwidth}
        \centering
        \includegraphics[width=\textwidth]{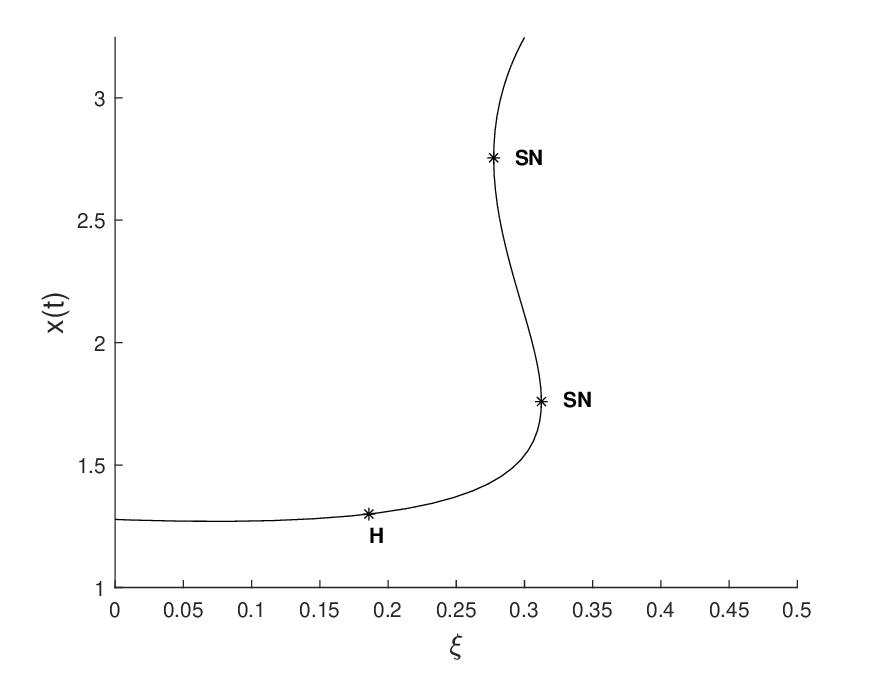}
        \caption{SN: Saddle-node bifurcation, H: Hopf bifurcation}
        \label{codim1}
    \end{subfigure}
    \hfill
    \begin{subfigure}[b]{0.45\textwidth}
        \centering
        \includegraphics[width=\textwidth]{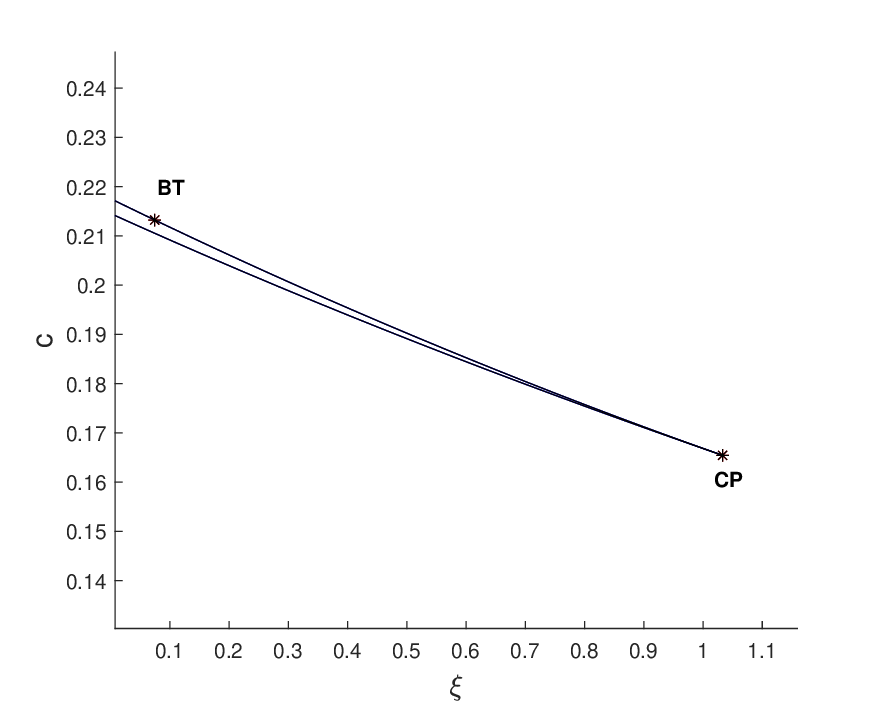}
        \caption{BT: Bogdanov-Takens bifurcation, CP - Codimension 2 cusp}
        \label{codim2}
    \end{subfigure}

    \vspace{0.5cm}

    \begin{subfigure}[b]{0.5\textwidth}
        \centering
        \includegraphics[width=\textwidth]{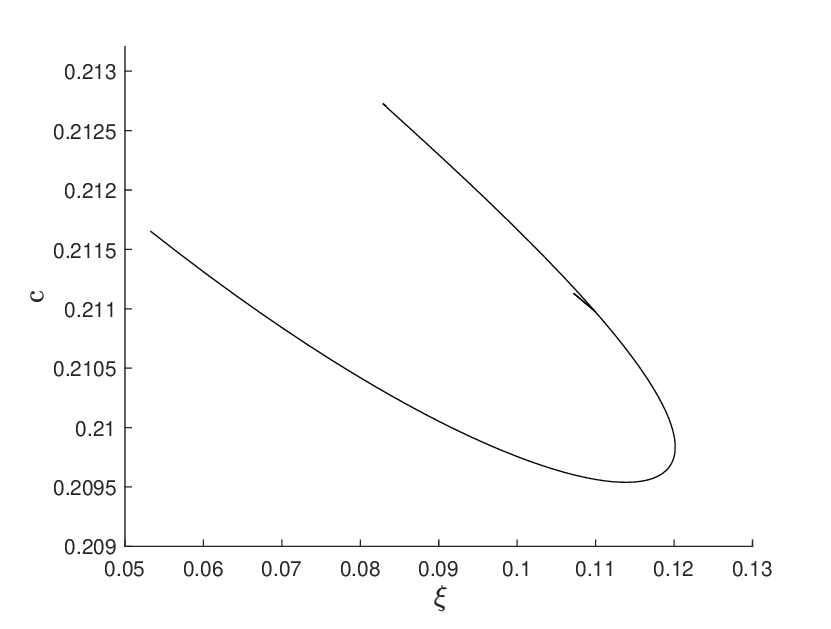}
        \caption{Homoclinic orbit predictor on parameter space ($\xi,c$)}
        \label{homo_curve}
    \end{subfigure}
    \caption{The figure shows the bifurcation analysis of the system \eqref{eq:CM_model}. Figure \ref{codim1} shows the bifurcation diagram with a change of parameter $\xi$. Figure \ref{codim2} shows codimension 2 bifurcations in ($\xi,c$) parameter plane. Figure \ref{homo_curve} shows the parameter space ($\xi,c$) where homoclinic orbits exist. The parameter used are $k = 10, \quad a = 0.3, \quad b = 0.47701, \quad \beta = 0.635, \quad d = 0.2.$}
    \label{BT_bifurcation}
\end{figure}

The resulting bifurcation diagram in the $(\xi,c)$-plane is shown in Figure \ref{BT_bifurcation}. For this choice of parameter space, the system is observed to admit three positive interior equilibrium points, in agreement with the analytical results obtained in the previous section. To further understand the local dynamics, a one-parameter bifurcation analysis is performed and presented in Figure~\ref{codim1}. The continuation reveals the existence of two saddle-node bifurcations and one Hopf bifurcation as the bifurcation parameter varies. The presence of multiple saddle-node bifurcations confirms the coexistence of multiple interior equilibria, while the Hopf bifurcation indicates the onset of oscillatory dynamics. Motivated by the proximity of one saddle-node bifurcation to the Hopf bifurcation, we conduct a two-parameter continuation in the $(\xi,c)$-plane in a neighborhood of these bifurcation points. The corresponding codimension-two bifurcation structure is illustrated in Figure~\ref{codim2}. The numerical results indicate the occurrence of a Bogdanov--Takens (BT) bifurcation as well as a cusp bifurcation of codimension two.

Thus, the question posed in the next subsection is can the homoclinic orbit be approximated and visualized, which has been worked on going forward. 

\subsection{First order approximation of Homoclinic orbit around BT bifurcation}

Bogdanov-Takens (BT) bifurcation of codimension two plays a crucial role in understanding the dynamics of system \eqref{eq:CM_model} as the existence of BT bifurcation also implies existence of homoclinic orbit to saddle equilibria near the bifurcation parameters ($\xi,c$). These local homoclinic orbits can be found in the 2D invariant center manifolds.

We start studying the homoclinic orbits and predicting the normal form of the homoclinic orbits using the normal form for the Bogdanov-Takens bifurcation as can be seen in \eqref{eq:unfolding_system6}.

The parametric normal form of BT-bifurcation for system \ref{eq:CM_model} is given by \\
\begin{equation} 
\left\{\begin{array}{l}\label{eq:unfolding_system7}
\displaystyle \dot{x}=y,\\
\displaystyle \dot{y}=\eta_1+\eta_2y+x^2 +bxy + R(x,y,\varepsilon)
\end{array}\right.
\end{equation}

We truncate the higher-order terms and do rescaling using transformation as below: \\
\begin{equation}
\begin{aligned}    
&x=\epsilon^2 u, y=\epsilon^3 v, \eta_1=-4\epsilon^4, \\
    &\eta_2=b\epsilon^2 \tau, \epsilon t=\xi
\end{aligned}
\end{equation}

Then, we have
\begin{equation}
    \left\{ \begin{array}{l}\label{homo1}
        \frac{du}{d\xi}  = v  \\
         \frac{dv}{d\xi} = -4+u^2+\epsilon bv(\tau+u)+\mathcal{O}(\epsilon^2)
    \end{array}\right.
\end{equation}
where $0<\epsilon \ll 1$ and $\tau$ are new parameters.\\
Transforming \ref{homo1} into higher-order differential equation we have
\begin{equation}\label{homo2}
u''-u^2+4=\epsilon bv(\tau+u)+\mathcal{O}(\epsilon^2)
\end{equation}

For $\epsilon=0$, the system is Hamiltonian with first integral as,
\begin{equation}\label{homo3}
    u''=-4+u^2 \Rightarrow H(u,v)= \frac{v^2}{2}+4u-\frac{u^3}{3}=s.
\end{equation}

The equilibria of \ref{homo3} are saddle (2,0) and focus (degenerate) (-2,0) for sufficiently small $\epsilon>0$. The focus is stable if $b>0$ or unstable. \\
So, a solution of system \ref{homo3} is

$\begin{pmatrix}
u(\xi) \\
v(\xi) \\
\epsilon \\
\tau
\end{pmatrix} \in C^1(\mathbb{R}^2) \times \mathbb{R} \times \mathbb{R}$
where u,v are solutions such that 
$\lim_{\xi \to \infty} \begin{pmatrix}
    u(\xi)\\ v(\xi) \end{pmatrix}$ and $\lim_{\xi \to \infty} \begin{pmatrix}
    u'(\xi)\\ v'(\xi) \end{pmatrix}$ exists, and defines a homoclinic orbit to saddle (2,0) of \ref{homo1} for parameteric value $(\epsilon,\tau)$.\\

The homoclinic solution is assumed by fixing $v(0)=0$, i.e., the orbit at $\xi=0$ passes the u-axis.

So, the homoclinic level curve for system \ref{homo1} can be given as 
\begin{equation}
    \Gamma_s=\Big\{(u,v): \frac{-16}{3}<s<\frac{16}{3}\Big \}.
\end{equation}
So as $s\to -16/3$, the level curve moves towards the equilibrium (-2,0) and as $s\to 16/3$, the level curve converges to the homoclinic orbit.\\
Lets assume the homoclinic orbit solution is approximated as 
\begin{equation}\label{homo_sol}
    \begin{pmatrix}u(\xi)\\v(\xi)\\\tau\end{pmatrix} = \begin{pmatrix}u_0(\xi)\\v_0(\xi)\\\tau_0\end{pmatrix}+\epsilon \begin{pmatrix}u_1(\xi)\\v_1(\xi)\\\tau_1\end{pmatrix}+\mathcal{O}(\epsilon^2)
\end{equation}

Substituting \ref{homo_sol} into \ref{homo1} and ordering the $\epsilon$ terms we have,\\
$\mathcal{O}(\epsilon^0) : u_0'' -u_0^2+4=0$\\
$\mathcal{O}(\epsilon^1) : u_1'' -2u_0 u_1=bu_0'(\tau_0+u_0)$.

Solving for $\mathcal{O}(\epsilon^0)$ as can be seen in \cite{beyn_numerical_1994}, the Hamiltonion equation we have 
\begin{equation}
    \begin{aligned}\label{zero_sol}
        \ln &\abs{\frac{\sqrt{u_0+4}-\sqrt{6}}{\sqrt{u_0+4}+\sqrt{6}}} -2\sqrt{2}\xi +C=0 \\
        \text{Solving and transforming to trigonometry functions,}\\
        u_0 &= 2-6sech^2(\xi) \\
        v_0 &= 12 sech^2(\xi)tanh(\xi)
    \end{aligned}
\end{equation}

Now, solving for $\mathcal{O}(\epsilon^1)$, we solve
$u_1''-2 u_0 u_1 = b v_0 (\tau_0+u_0)$ and $v_1(0)=u'_1(0)=0$.

Let $\{q_1,q_2\}$ be two independent solution to the homogeneous problem. A trivial solution to the homogeneous equation $u_1''-2 u_0 u_1 =0$ is $q_1(\xi)=v_0(\xi)$.

It can be solved as in \cite{beyn_numerical_1994, kuznetsov_improved_2014},\\
$q_2=2cosh^2(\xi)+5+\frac{15\xi sinh(\xi)}{cosh^3(\xi)}-\frac{15}{cosh^2(\xi)}. $\\

Thus, we have two independent solutions $\{q_1,q_2\}$ for homogeneous problem. So, the general solution can be described as
\begin{equation}
u_1(\xi)=\left( C_{21}-\int \frac{q_2\,b\,u_0'(\tau_0+u_0)}{W(q_1,q_2)}\,dx \right)q_1 +\left( C_{22}-\int \frac{q_1 b u_0'(\tau_0+u_0)}{W(q_1,q_2)}\,dx \right)q_2,
\end{equation}
Let, it be denoted as, $u_1=(C_{21}-g)q_1+(C_{22}+f)q_2$, where $C_{21}$ and $C_{22}$ are the integration constants and 
\begin{equation}
    \begin{aligned}\label{solution_pre}
        f(\xi) &= \frac{b}{35}\frac{sinh^3(\xi)(7\tau_0-10)}{cosh^3(\xi)}+\frac{3b}{70}\frac{sinh^3(\xi)(7\tau_0-10)}{cosh^5(\xi)}-\frac{9b}{7}\frac{sinh^3(\xi)}{cosh^7(\xi)}\\
        g(\xi) &= \frac{6b}{7}\log(2 cosh(\xi)) + \xi \frac{b}{28}\frac{sinh(\xi)(7\tau_0-10)}{cosh(\xi)}+\frac{b}{28}\frac{(-7\tau_0+1)}{cosh^2(\xi)}+\xi \frac{b}{56} \frac{sinh(\xi)(7\tau_0-10)}{cosh^3(\xi)}+ \frac{3b}{56}\frac{(7\tau_0+30)}{cosh^4(\xi)}\\
        &+\xi \frac{3b}{56}\frac{sinh(\xi)(-7\tau_0-20)}{cosh^5(\xi)}-\frac{45b}{28}\left(\frac{1}{cosh^6(\xi)} - \xi \frac{sinh(\xi)}{cosh^7(xi)} \right) - b \left( \frac{\tau_0}{8} + \frac{1}{28} +\frac{6}{7}\log2\right)
    \end{aligned}
\end{equation}

Solving \ref{solution_pre} with boundary conditions we have, $\tau_0=\frac{10}{7}$ and $C_{22}=0$.\\
Then, solving $u_1(\xi)$ and using $u'_1(0)=0$, we have $C_{21}=0$.\\
Thus, the solution for first order equation is\\
\begin{equation}\label{solution_homo1}
\left\{
\begin{aligned}
u_1(\xi) &= -\frac{72}{7} b \frac{\sinh(\xi)\log(\cosh(\xi))}{\cosh^3(\xi)} \\
v_1(\xi) &= -\frac{72}{7} b \frac{\sinh^2(\xi)+\left(1-2\sinh^2(\xi)\log(\cosh(\xi))\right)}{\cosh^4(\xi)}
\end{aligned}
\right.
\end{equation}

Thus, the first order approximation for the homoclinic orbits for the BT normal form \ref{eq:Perturbed_CM_model} is given by

\begin{equation}\label{solution_homo}
\left\{
\begin{aligned}
x(t) &= \epsilon^2\big(u_0(\epsilon t)+\epsilon u_1(\epsilon t)\big) \\
y(t) &= \epsilon^3\big(v_0(\epsilon t)+\epsilon v_1(\epsilon t)\big) \\
\eta_1 &= -4\epsilon^4  \\
\eta_2 &= \frac{10}{7}\epsilon^2 b 
\end{aligned}
\right.
\end{equation}

This completes the approximation of the normal form for first order homoclinic orbit solution.

The normal form \eqref{solution_homo} provides a tangential approximation (First order approximation) of the family of homoclinic orbits which arise around the Bogdanov-Takens bifurcation point. It is well known that, in a neighborhood of a Bogdanov-Takens bifurcation, homoclinic orbits may arise. Consistent with this theoretical prediction as in \eqref{solution_homo} continuation numerically reveals the presence of a homoclinic bifurcation predictor curve in the $(\xi,c)$-parameter space, as shown in Figure \ref{homo_curve}. Any point of the homoclinic predictor curve provides a homoclinic orbit around the BT bifurcation point. For parameter values chosen along this curve, the system exhibits a homoclinic orbit associated with a saddle equilibrium. . 

\begin{figure}[htp!]
  \centering
  \includegraphics[width=\textwidth]{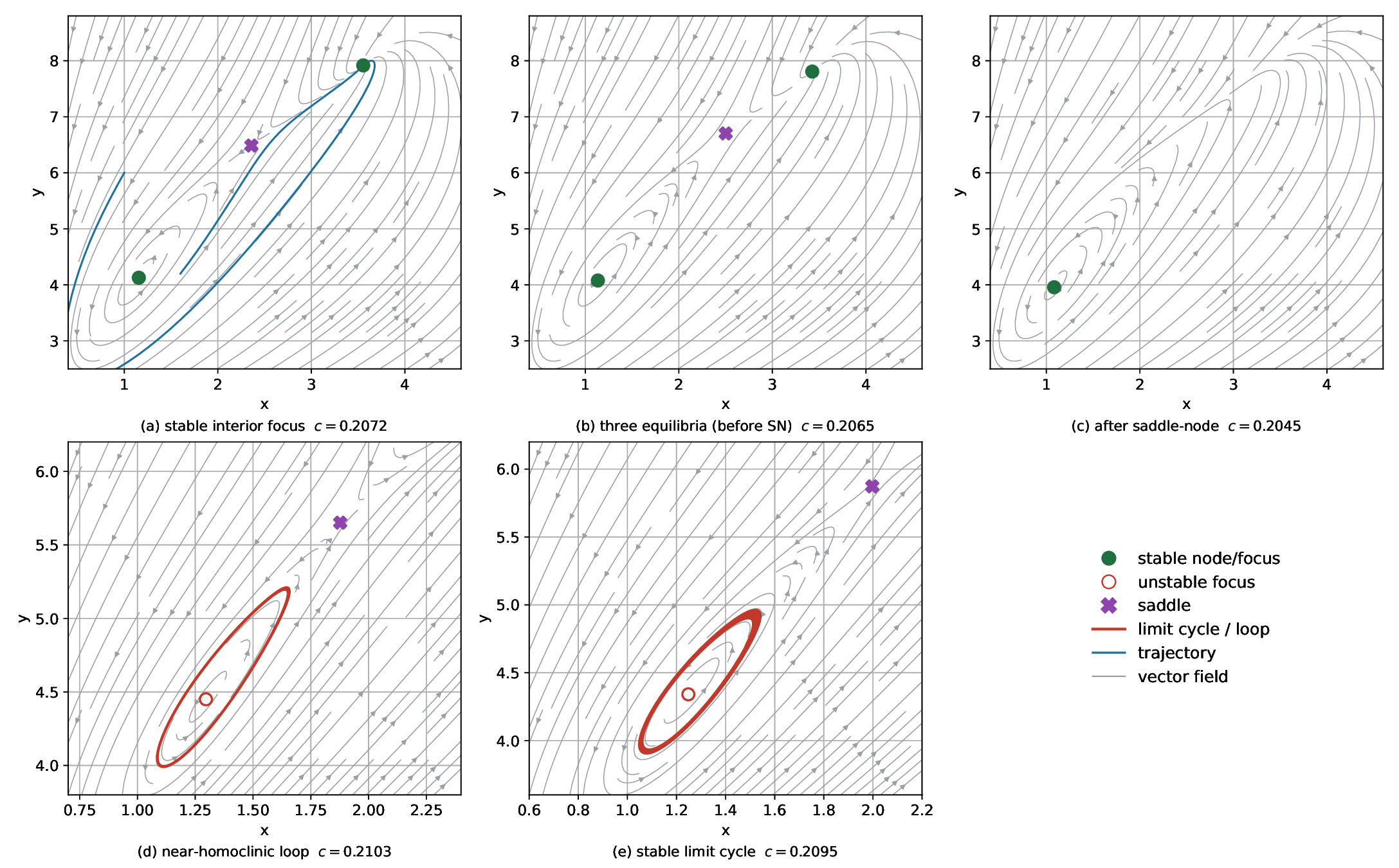}
  \caption{Phase portraits across the Bogdanov-Takens neighbourhood by changing $c$ and keeping $\xi=0.314$ fixed. The figures shows the unfolding on the homoclinic orbit as we decrease $c$.}
  \label{fig:portraits}
\end{figure}

\begin{figure}[htp!]
  \centering
  \includegraphics[width=\textwidth]{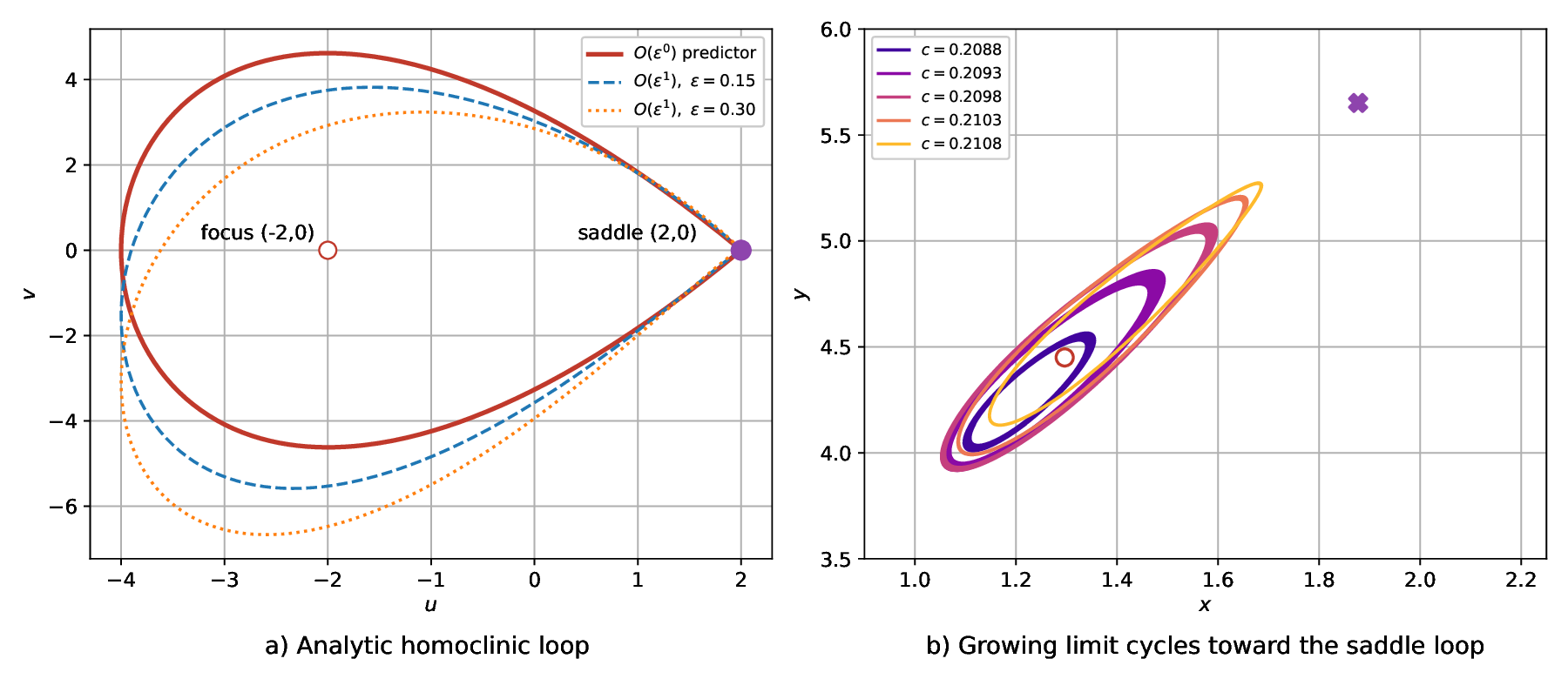}
  \caption{Homoclinic loop around the interior focus at $\xi=0.314$, $c\approx0.2114$.
           In Figure \ref{fig:homoclinic}a: The approximation from the normal form equation \eqref{solution_homo1} can be seen with change in $\epsilon$. Figure \ref{fig:homoclinic}b: The change in shape and size of the homoclinic orbit to stable limit cycle by changing parameter $c$ is seen where the limit cycles grow towards the saddle loop.}
  \label{fig:homoclinic}
\end{figure}

Equations \eqref{solution_homo1}-\eqref{solution_homo} provide a quantitative approximation of the homoclinic orbit. If the dynamics is carefully studied as seen in Figure \ref{fig:portraits} the unfolding of the bifurcation can be observed. As $c$ is decreased the three interior equilibrium comes together for a saddle node bifurcation as seen in Figure~\ref{fig:portraits}a-c and we are left with a single interior equilibrium point. The singular equilibrium changes stability causing the birth of stable limit cycle through the formation of a homoclinic orbit as observed in Figure~\ref{fig:portraits}d-e.
Further, the approximation of the homoclinic orbit is validated in Figure \ref{fig:homoclinic} where with different values of $\epsilon$, the approximation of normal form is produced. With the increaser of parameter $c$ it is observed that the homoclinic orbit transforms to limit cycles which increase in size and keep growing towards a saddle loop.

\section{Chemical Reaction Networks and Deficiency}
\label{crn5}

A chemical reaction network (CRN) consists of a finite set of
species $S=\{X_1,\ldots,X_m\}$ and a finite set of reactions $R$.
Each reaction has the form
\[
    \sum_{i=1}^{m}a_{ji}X_i
    \xrightarrow{k_j}
    \sum_{i=1}^{m}b_{ji}X_i,
\]
where $a_{ji},b_{ji}\in\mathbb{Z}_{\geq 0}$ are stoichiometric
coefficients and $k_j>0$ is a rate constant. The formal sums on
either side of a reaction are called complexes. Under
mass-action kinetics, the concentration $x_i(t)$ of species
$X_i$ evolves according to
\begin{equation}
    \frac{dx_i}{dt}
    =
    \sum_{j=1}^{|R|}
    k_j(b_{ji}-a_{ji})
    \prod_{r=1}^{m}x_r^{a_{jr}},
    \qquad i=1,\ldots,m.
\end{equation}
Thus, a mass-action CRN induces a system of autonomous
polynomial ODEs
\cite{HornJackson1972_complex_balancing,feinberg2019foundations}.

The deficiency of a CRN is the nonnegative integer
\begin{equation}
    \delta=n-\ell-s,
    \label{eq:deficiency}
\end{equation}
where $n$ is the number of distinct complexes, $\ell$ is the
number of linkage classes, and $s$ is the dimension of the
stoichiometric subspace. Linkage classes are the connected
components of the reaction graph obtained by treating
complexes as vertices and ignoring reaction directions.
The stoichiometric subspace is
\[
    \mathcal{S}
    =
    \operatorname{span}
    \{b_j-a_j:j=1,\ldots,|R|\},
\]
where $a_j=(a_{j1},\ldots,a_{jm})^{T}$ and
$b_j=(b_{j1},\ldots,b_{jm})^{T}$ represent the reactant and
product complexes of reaction $j$, respectively.
Each vector $b_j-a_j$ describes the net change in species
counts caused by that reaction, and $s=\dim\mathcal{S}$
\cite{Horn1972_deficiency_zero,feinberg2019foundations}.

In this work, we use deficiency as a structural metric in
comparing the potential richness of the dynamics supported
by the CRN realizations of our models, rather than applying
deficiency theorems to establish stability. Specifically,
deficiency measures the difference between the reaction
graph's incidence-space dimension, $n-\ell$, and the
stoichiometric-subspace dimension, $s$. A larger deficiency
reflects a greater gap between these dimensions and may
be compatible with richer dynamical behavior, but does not
guarantee that such behavior occurs. The actual dynamics
depend on the network structure and kinetic parameters.
Since an ODE system may admit multiple CRN realizations,
each reported deficiency refers to the particular
realization used in our analysis. We draw inspiration from the following result, in which a a series of actions $E1–E6$ is performed on a CRN $N$ to yield an enlarged CRN $N^{'}$. These include adding a reaction, or a new species to $N$. We paraphrase the following result from \cite{gutierrez2023deficiency}, 

\begin{theorem}
\label{thm:t51}
    If $N^{'}$ is a chemical reaction network obtained from a
network $N$ by one of the operations $E1–E6$, then
$\delta(N') \geq \delta(N)$,
where $\delta(N)$ denotes the deficiency of $N$.
\end{theorem}

The above theorem \ref{thm:t51}, is proved by explicitly showing that under the actions $E1–E6$, the deficiency cannot decrease - only increase or stay constant. To this end, ee next provide the following paraphrased result from \cite{gutierrez2023deficiency}, which we will also use henceforth.

\begin{lemma}
\label{lem:adding_reactions}
Let $C$ and $D$ be complexes. Consider a network $\mathcal{N}'$ that is obtained from a network $\mathcal{N}$ by adding the reaction $C \rightarrow D$ (where $C \rightarrow D$ is not a reaction of $N$) or the pair of reversible reactions $C \rightleftharpoons D$ (where neither $C \rightarrow D $ nor $C \leftarrow D$ is a reaction of $N$). Then, $\delta(\mathcal{N}')-\delta(\mathcal{N}) = 0$ or $\delta(\mathcal{N}')-\delta(\mathcal{N})  = 1$.
\end{lemma}

Note the CRN's considered in \cite{gutierrez2023deficiency, banaji2025inheritance} consist of ODE's of polynomial type. The predator-prey models we consider do not fall into this class - but it is interesting to ask similar questions for CRN's of biological control type. We consider three classical predator-prey models with predator dependent functional response, and the associated model when additional food is added.
In Table \ref{tab:sum_def}, we report the deficiency and codim for the systems with varying functional responses. The deficiency is calculated using the \textit{CRNTAnalysis} tool \cite{Biswas_CRNTAnalysis_Chemical_Reaction} introduced in \cite{verma2026investigationadditionalfoodmodels}.

\begin{table}[h]
\caption{Summary of deficiency and higher-codimension with varying functional responses}
\label{tab:sum_def}
\centering
{%
\begin{tabular}{|C{3.5cm}|C{0.5cm}|C{1.5cm}|C{5cm}|C{0.5cm}|C{1.5cm}|}
\hline
\multicolumn{3}{|c}{Without AF} &  \multicolumn{3}{|c|}{With AF} \\
\hline
Functional form & \centering $\delta$ & Higher-codim & Functional form & \centering $\delta$ & Higher-codim \\
\hline\hline
\multirow{2}{*}{\centering $F(x,y) = \frac{x}{1 + ax + b y + cxy}$}
& \multirow{2}{*} {9} &\multirow{2}{*} {NA*}
& $F(x,y,\xi) = \frac{x}{1 + a(x+\xi) + b y + c(x+\xi)y}$
& \multirow{2}{*}{10} &\multirow{2}{*}{2} \\ &  
& \vspace{1mm}\cite{yuan2025stability}
& \vspace{1mm} $G(x,y,\xi) = \frac{x+\xi}{1 + a(x+\xi) + b y + c(x+\xi)y}$ & & \\
\hline

\multirow{2}{*}{\centering $F(x,y) = \frac{x}{1 + ax + b y}$}
& \multirow{2}{*}{6} &\multirow{2}{*}{NA*}
& $F(x,y,\xi) = \frac{x}{1 + a(x+\xi) + b y}$
& \multirow{2}{*}{7} & \multirow{2}{*}{NA*} \\ 
& 
& \vspace{1mm}\cite{cantrell2001dynamics}
& \vspace{1mm} $G(x,y,\xi) = \frac{x+\xi}{1 + a(x+\xi) + b y}$ & & \vspace{1mm}\cite{prasad2013dynamics, BWP26} \\
\hline

\multirow{2}{*}{\centering $F(x,y) = \frac{x}{\alpha y + x}$} & \multirow{2}{*}{6}& \multirow{2}{*}{NA*}
& $F(x,y,\xi) = \frac{x}{\alpha y + x + \xi}$ & \multirow{2}{*}{7} & \multirow{2}{*}{NA*} \\ 
 & & \vspace{1mm}\cite{kuang1998global, li2007heteroclinic} & \vspace{1mm} $G(x,y,\xi) = \frac{x+\xi}{\alpha y + x + \xi}$ & & \vspace{1mm}\cite{kumar2018predator} \\
\hline

\end{tabular}%
}

\vspace{0.1cm}
 \raggedright
 \textbf{Note: }{NA* indicates that no higher-codimension bifurcations were reported in the cited literature; the analysis was limited to stability, global dynamics, and/or codimension-1 bifurcations.}
\end{table}

We first define the following actions following \cite{gutierrez2023deficiency, banaji2025inheritance},

\begin{itemize}
    \item $O1$: The action of adding a constant additional food quantity $\xi$ to the functional response $F(x,y)$ and to the numerical response $G(x,y)$ to yield $F(x,y,\xi)$, $G(x,y,\xi)$.

    \item $O2$: The action of adding a $cxy$ term to $F(x,y)$, $G(x,y)$, or to $F(x,y,\xi)$, $G(x,y,\xi)$, of BD and/or RD type, to yield a response of CM type.
\end{itemize}
We next provide a generalization of Lemma \ref{lem:adding_reactions} in the following lemma.
\begin{lemma}
\label{lem:general_adding_reaction}
   Consider two reaction networks $\mathcal{N}_0$ and $\mathcal{N}_k$, where $\mathcal{N}_k$ is formed from $\mathcal{N}_0$ by introducing additional reactions and complexes. Specifically, we add either irreversible reactions of the form $C\rightarrow D$ or reversible reactions of the form $C\rightleftharpoons D$, where $C$ and $D$ are complexes such that none of these reactions are present in $\mathcal{N}_0$. If we introduce $k$ such reactions into $\mathcal{N}_0$, with $k>1$ and $k\in\mathbb{N}$, to obtain $\mathcal{N}_k$, then we have
    \[\delta(\mathcal{N}_k)-\delta(\mathcal{N}_0)\leq k\]
\end{lemma}

\begin{proof}
   When $k=1$, this scenario coincides with the framework of Lemma 3.2 (Lemma \ref{lem:adding_reactions} in this paper) in \cite{gutierrez2023deficiency}. In particular, Lemma \ref{lem:adding_reactions} implies that $\delta(\mathcal{N}_k)-\delta(\mathcal{N}_0)\leq 1$. If we introduce more than one new reaction of the form $C\rightarrow D$ or $C\rightleftharpoons D$ into $\mathcal{N}_0$, then after each insertion we obtain an intermediate reaction network $\mathcal{N}_i$ for every $i\in \mathbb{N}$ with $0<i<k$. Consequently, we obtain the following sequence of network transformations: $\mathcal{N}_0\rightarrow\mathcal{N}_1\rightarrow\mathcal{N}_2\dots\rightarrow\mathcal{N}_{k-1}\rightarrow\mathcal{N}_k$. By Lemma \ref{lem:adding_reactions}, for each step in this sequence we have $\delta(\mathcal{N}_{i+1})-\delta(\mathcal{N}_{i})\leq 1$ for all $i\in \mathbb{N}$ with $0\leq i< k$. Therefore, we obtain,
    \begin{equation*}
        \begin{split}
            \sum_{i=0}^{k-1}\delta(\mathcal{N}_{i+1})-\delta(\mathcal{N}_{i})&\leq \sum_{i=0}^{k-1}1\\
            \Rightarrow\delta(\mathcal{N}_{k})-\delta(\mathcal{N}_{0})&\leq k
        \end{split}
    \end{equation*}
\end{proof}

Based on this result, we present the following lemma.

\begin{lemma}
\label{lem:bounded_deficiency_change}
    Let $\mathcal{N}$ be a CRN. Suppose we apply operations O1 and O2 successively. Let $k$ denote the total number of these operations carried out sequentially on $\mathcal{N}$ to produce a new CRN $\mathcal{N}'$. Then we have
    \[\delta(\mathcal{N}')-\delta(\mathcal{N})\leq k\]
\end{lemma}

\begin{proof}

We proceed via a direct computation.
 Note, the models we consider are not of polynomial type, rather the source terms include rational functions, inherent to the biological modeling. Thus further computations are needed, which we elucidate with the CM model with and without AF. Consider the CM model without additional food,

\begin{equation} \label{eq:model_drift_cann_noajf}
\begin{aligned}
 \Dot{x} = x\left(1-\frac{x}{k}\right) - \frac{xy}{1 + ax + b y + cxy}\qquad\qquad
 \Dot{y} = \frac{\beta x y}{1 + ax + b y + cxy}  - d y 
 \end{aligned}
 \end{equation}

 To make $\Dot{x},\Dot{y}$ represent the rate equation of a CRN, we considering $s=\frac{1}{1 + ax + b y + cxy}$. Then equation \eqref{eq:model_drift_cann_noajf} becomes
 \begin{equation} \label{eq:model_drift_cann_noajf_substitute}
\begin{aligned}
 \Dot{x} = x-\frac{1}{k}x^2-xys\qquad\qquad
 \Dot{y} = \beta xys  - d y
 \end{aligned}
 \end{equation}
 
 Since $S$ is considered as a new species with species concentration $s$ that computes $\frac{1}{1 + ax + by + cxy}$, we now calculate $\frac{ds}{dt}$
 \begin{equation}
     \label{eq:s_derivative}
     \begin{split}
        \Dot{s}&=\frac{ds}{dt}=\frac{ds}{dx}\frac{dx}{dt}\qquad \bigg(where,\ \frac{ds}{dx}=-\bigg(\frac{1}{1+x}\bigg)^2=-s^2\bigg)\\
        \Rightarrow \Dot{s}&=as^3xy - as^2x + bd s^2y - b\beta s^3xy + cd s^2xy - c\beta s^3x^2y + cs^3xy^2 - cs^2xy + \frac{a}{k}s^2x^2 + \frac{c}{k}s^2x^2y \\
        &\bigg(substituting\ value\ of\ \frac{ds}{dx}\ and\ \frac{dx}{dt}\bigg)
     \end{split}
 \end{equation}

 The ODE system thus generated represents the following reaction network
 \begin{equation}
\label{eq:crn_cm_noaf}
\begin{split}
& X+Y+S \xrightarrow{1} Y+S
  \qquad X \xrightarrow{1} 2X
  \qquad 2X \xrightarrow{1/k} X \qquad X+Y+S \xrightarrow{e} X+2Y+S \qquad  Y \xrightarrow{d} \varnothing\\
& X+2S \xrightarrow{a} X+S \qquad X+2Y+3S \xrightarrow{c} X+2Y+4S \qquad X+Y+2S \xrightarrow{c} X+Y+S
 \\
& X+Y+3S \xrightarrow{a} X+Y+4S \qquad X+Y+2S \xrightarrow{cd} X+Y+3S \qquad 2X+Y+3S \xrightarrow{c\beta} 2X+Y+2S
  \\
& Y+2S \xrightarrow{bd} Y+3S
  \qquad X+Y+3S \xrightarrow{b\beta} X+Y+2S \qquad 2X+Y+2S \xrightarrow{c/k} 2X+Y+3S \\
& 2X+2S \xrightarrow{a/k} 2X+3S
\end{split}
\end{equation}

 On closer analysis, we observe that $ n=20$, $ l=8$, and $s=3$. As a result, we get $\delta=9$.

We now consider the CM model with AF,

\begin{equation} \label{eq:model_drift_cann_noajf1}
\begin{aligned}
\Dot{x} = x\left(1-\frac{x}{k}\right) - \frac{xy}{1 + a(x+\xi) + b y + c(x+\xi)y}\qquad\qquad
 \Dot{y} = \frac{\beta(x+\xi)y}{1 + a(x+\xi) + b y + c(x+\xi)y}  - d y 
 \end{aligned}
 \end{equation}

 To make $\Dot{x},\Dot{y}$ represent the rate equation of a CRN, we considering $s=\frac{1}{1 + a(x+\xi) + b y + c(x+\xi)y}$. Then equation \eqref{eq:model_drift_cann_noajf1} becomes
 \begin{equation} \label{eq:model_drift_cann_noajf_substitute1}
\begin{aligned}
 \Dot{x} = x-\frac{1}{k}x^2-xys\qquad\qquad
 \Dot{y} = \beta xys + \beta sy\xi  - d y
 \end{aligned}
 \end{equation}
 
 Since $S$ is considered as a new species with species concentration $s$ that computes $\frac{1}{1 + a(x+\xi) + b y + c(x+\xi)y}$, we now calculate $\frac{ds}{dt}$
 \begin{equation}
     \label{eq:s_derivative1}
     \begin{split}
        \Dot{s}&=\frac{ds}{dt}=\frac{ds}{dx}\frac{dx}{dt}\qquad \bigg(where,\ \frac{ds}{dx}=-\bigg(\frac{1}{1+x}\bigg)^2=-s^2\bigg)\\
        \Rightarrow \Dot{s}&=as^3xy - as^2x + bd s^2y - b\beta s^3xy - b\beta s^3y\xi + cd s^2xy + cd s^2y\xi - c\beta s^3x^2y - 2c\beta s^3xy\xi - c\beta s^3y\xi^2 \\
        & + cs^3xy^2 - cs^2xy + \frac{a}{k}s^2x^2 + \frac{c}{k}s^2x^2y \qquad\qquad \bigg(substituting\ value\ of\ \frac{ds}{dx}\ and\ \frac{dx}{dt}\bigg)
     \end{split}
 \end{equation}

 The ODE system thus generated represents the following reaction network
\begin{equation}
\label{eq:crn_cm_af}
\begin{split}
& X+Y+S \xrightarrow{1} Y+S
  \qquad X \xrightarrow{1} 2X
  \qquad 2X \xrightarrow{1/k} X \qquad 2X+Y+2S \xrightarrow{c/k} 2X+Y+3S\\
& Y \xrightarrow{d} \varnothing
  \qquad X+Y+S \xrightarrow{\beta} X+2Y+S
  \qquad Y+S \xrightarrow{\beta\xi} 2Y+S \qquad Y+3S \xrightarrow{b\beta\xi+c\beta\xi^2} Y+2S\\
& X+Y+3S \xrightarrow{a} X+Y+4S
  \qquad X+2S \xrightarrow{a} X+S\qquad 2X+Y+3S \xrightarrow{c\beta} 2X+Y+2S\\
& Y+2S \xrightarrow{bd+cd\xi} Y+3S
  \qquad X+Y+3S \xrightarrow{b\beta} X+Y+2S \qquad X+Y+3S \xrightarrow{c\beta\xi} X+Y+S\\
& 2X+2S \xrightarrow{a/k} 2X+3S
  \qquad X+Y+2S \xrightarrow{cd} X+Y+3S \qquad X+Y+2S \xrightarrow{c} X+Y+S\\
& X+2Y+3S \xrightarrow{c} X+2Y+4S
\end{split}
\end{equation}

 On closer inspection, we have $n=21$, $l=8$, and $s=3$. As a result, we get $\delta=10$.
Now we compare \eqref{eq:crn_cm_noaf} which has 15 reactions, to \eqref{eq:crn_cm_af} which has 18. By inspection, it is clear that there are 3 reactions $C \rightarrow D$ in \eqref{eq:crn_cm_af}, that are not in 
\eqref{eq:crn_cm_noaf}. Let us denote these by $C_{1} \rightarrow D_{1}$, $C_{2} \rightarrow D_{2}$, $C_{3} \rightarrow D_{3}$ We consider the sequence of intermediate networks networks,
\begin{equation}
    N \overset{C_{1} \rightarrow D_{1}}\rightarrow N_{1} \overset{C_{2} \rightarrow D_{2}}\rightarrow N_{2} \overset{C_{3} \rightarrow D_{3}}\rightarrow N^{'}
\end{equation}

Here, applying Lemma \ref{lem:general_adding_reaction} in this specific example, yields 
\[\delta(\mathcal{N}')-\delta(\mathcal{N})\leq 3\]
The general case follows by recursion. This proves the lemma.
\end{proof}

\begin{remark}
It is interesting to note that the specific
 numerical results in Table~\ref{tab:sum_def} give us a tighter bound on the difference of deficiencies than what we can prove at this juncture.
 \end{remark}
 
 To this end, we state the following conjecture,

\begin{Conj}
\label{conj:con1}
   Consider a predator prey model with general predator dependent functional response that satisfies the properties in $A1-A4$ and \eqref{eq:limits}. If this model is represented by a CRN with network $N$, and $N^{'}$ is the chemical reaction network obtained from $N$ by the operation $O1-O2$, then  
   \[\delta(N^{'})- \delta(N) = 1\].
\end{Conj}

On similar lines there is also work that investigates the bifurcation structure of a CRN say $N$, and the effect of that bifurcation still unfolding under a series of transformations to transform $N$ to $N^{'}$, \cite{banaji2025inheritance, banaji2026positive}. Much inspired by this we posit the following conjectures,

\begin{Conj}
\label{conj:con2}
   Consider a predator prey model with general predator dependent functional response that satisfies the properties in $A1-A4$ and \eqref{eq:limits}. If this model is represented by a CRN with network $N$, and $N^{'}$ is the chemical reaction network obtained from  $N$ by the operation $O1$, then if $N$ admits a local bifurcation $B$, so does $N^{'}$.
\end{Conj}

\begin{Conj}
\label{conj:con3}
   Consider a predator prey model with general predator dependent functional response that satisfies the properties in $A1-A4$ and \eqref{eq:limits}. If this model is represented by a CRN with network $N$, and $N^{'}$ is the chemical reaction network obtained from  $N$ by the operation $O2$, then if $N$ admits a  bifurcation of co-dimension $c$, then $N^{'}$ will possess a bifurcation of co-dimension $c^{'}$, where $c^{'} > c$.
\end{Conj}

\section{Discussion}\label{discussion}

In the current work we investigate a generalized pest-predator framework motivated by the practice of biological control, in the presence of additional food resources. The proposed model incorporates a broad class of predator dependent functional responses that unify several classical functional responses, including the Beddington-DeAngelis, Crowley-Martin, and ratio - dependent responses. This unified framework allows us to investigate multiple ecological mechanisms simultaneously: predator interference, handling effects, mutual interference, and external food supplementation. We first established the well-posedness of the model by proving positivity, boundedness, and global existence of solutions. These properties ensure that the model is biologically meaningful, as population densities remain non-negative and bounded for all time. We also study the local and global dynamics of the generalized model. The generalized model shows parameter regimes where both the prey or predator can get benefit based on the additional food quantity and the competition the alternate food source causes. The prey-free equilibrium is studied to show the global stability under parametric restrictions.

To study the slow phase dynamics near bifurcations caused by numerous interior equilibrium point, the most generalized Crowley- Martin(CM) functional response is chosen and global bifurcation dynamics are studied. For the Crowley-Martin formulation, the interior equilibrium condition reduces to a cubic equation, which when observed shows that up to three positive equilibria may exist. This multiplicity leads to potential bistability or multistability, where the long-term outcome of the system depends strongly on initial conditions. From a pest management perspective, such regimes may correspond to alternative ecological states, for example low-pest versus high-pest abundance states. The cubic equation causing three positive interior equilibria in the case of CM with AF, has several distinct biological control advantages over the BD or RD responses. To recap, with the BD response, we have at most 2 interior equilibrium. The coexistence state is locally attracting for certain initial
prey/predator data, while the rest of the initial values are attracted towards the pest-free state. The division
of the phase into these two regimes is via a separatrix, which is essentially the stable manifold of the other coexistence state, separating the phase into two major regions, the prey-free stability region and the coexistence stability region, where both species can survive. The pest free state is an artificial construct, because choosing very low (essentially negligible) initial conditions of predators, one can be attracted to the pest free state - which is a by product of system dynamics, rather than biological control. However, in the CM case, choosing low initial conditions of predators, can attract orbits to the (lower) interior equilibrium, where pest densities are maintained at low levels, and could be targeted subsequently by other control agents such as parasitoids or insecticide.

The outcome of the global analysis is the occurrence of
Bogdanov-Takens (BT) bifurcation in the system. The existence of this degenerate equilibrium was established using normal form theory, and its unfolding was also derived to carefully analyze the dynamics in a neighborhood of the BT point in Theorem~\ref{thm:BT_unfolding}. As an organizing center, the BT bifurcation  gives rise to several local and global dynamical behaviors, including saddle-node bifurcations, Hopf bifurcations, and the emergence of homoclinic orbits. Some of these dynamical behaviors have been illustrated in Figure~\ref{fig:phase_portraits_CM}. Such co-dimension two bifurcations are seen in Figure \ref{BT_bifurcation}. As a result, small variations in relevant parameters may lead to dramatic qualitative shifts in the population dynamics. Of particular interest and theoretically less explored dynamics in ecological models is the formation of the homoclinic orbits emanating from the BT point. In the present study, we found a first-order approximation of the homoclinic bifurcation curve using the center manifold theory. The numerical validation, the global dynamics and the change in shape has been studied in Figure \ref{fig:portraits}-\ref{fig:homoclinic}. 

We next discuss potential applications of our work to a specific pest of current interest in the midwestern United States. The invasive soybean aphid, \textit{Aphis glycines} Matsumura (Hemiptera: Aphididae), native to Asia, has rapidly became a major pest of soybean production \cite{rhainds2008toward}. It requires two different host plants during its development, primarily Buckthorn \textit{(Rhamnus cathartica L.)}, over the winter, and soybean plant \textit{Glycine max (L.) Merr.} \cite{tilmon2011biology}, during the summer. Soybean aphids can colonize nearly all above-ground parts of the soybean plant causing yield losses of up to 40\% when left uncontrolled \cite{song2006profitability,kim2008economic}, enunciating the importance of effective management strategies - different from 
insecticide use which has increased a 130-fold since the aphids establishment. These are environmentally detrimental, and furthermore, soybean aphid populations have developed resistance to many of these insecticides \cite{hanson2017evidence}.
These issues call for multiple approaches such as cultural methods, chemical controls, use of aphid-resistant cultivars, and biological control \cite{rutledge2004soybean,hodgson2012management,johnson2009probability}. An understudied area is the impact of predator interference on biological control programs for the aphid. A useful takeaway from the current results is to compare control when there is interference, CM, BD or RD responses, to when there is none, as well as control within the CM, BD or RD responses.

This study also examines the deficiency of the underlying chemical reaction networks (CRNs) for these predator-prey models. While the Bogdanov-Takens (BT) mechanism provides a parameter-dependent perspective on dynamical richness, the deficiency concept which is rooted in Chemical Reaction Network Theory, offers a parameter-independent approach to evaluating the structural complexity of the system. Consequently, this work highlights an additional metric and interpretation of dynamical richness in predator-prey models. Table~\ref{tab:sum_def} summarizes changes in the structural deficiencies and higher-codimension dynamics when additional food (AF) is incorporated into the predator-prey models across the three functional responses. It can be noticed that in each case, the introduction of AF increases the deficiency by $1$. Interestingly, the underlying network-level mechanism responsible for the increase is the same in all these cases. The incorporation of AF adds a new complex to an existing class, while keeping both the number of linkage classes and the stoichiometric rank unchanged. In other words, $n$ increases by $1$ whereas $\ell$ and $s$ remain the same, accounting for a one-unit increase in the deficiency.

However, the dynamical implications of this structural change depend strongly on the functional response. For the classical BD model, there is at most one positive interior equilibrium, which excludes the possibility of interior saddle-node bifurcation arising from the coalescence of two positive equilibria and hence the associated Bogdanov-Takens (BT) mechanism. With AF, Wickramsooriya et al. \cite{BWP26} established existence of two interior equilibria, but no higher-order bifurcations were reported. Thus, although AF increases the structural deficiency of the BD model, it does not necessarily lead to emergence of higher-order bifurcations.

The RD model gives similar dynamics. AF produces the same network-level change as in the BD model (increasing the deficiency from $6$ to $7$), the AF model permits two possible interior equilibrium. As a result, the interior saddle-node coalescence becomes a possibility - however no higher-codimension bifurcation was reported in the cited AF study \cite{kumar2018predator}. In any event, we posit that the additional food $\xi$, preserves bifurcation structure, as seen in conjecture \ref{conj:con2}.

The CM model is structurally richer even in the absence of AF, with a larger deficiency $9$ and the possibility of two interior equilibria. However, to the best of our knowledge, higher-codimension bifurcations have not been reported for the classical CM model without AF. With AF, the deficiency increases to $10$, and our analysis establishes the existence of a BT bifurcation of codimension at least $2$. In this work, we restrict our analysis to the codimension-$2$ characterization. The presence of $3$ interior equilibria suggests that further degeneracies and higher-codimension dynamics may be possible; establishing this requires detailed higher-order analysis and is left for future work. However, we posit that the CM response can create a higher co-dimensional bifurcation, as seen via conjecture \ref{conj:con3}.

Overall, these comparisons indicate that deficiency captures an aspect of the network's structural complexity, but does not by itself determine the bifurcation codimension. The emergence of higher-codimension dynamics also depends on the nonlinear form of the functional response and the equilibrium geometry. The deficiency gap of 1 as per conjecture \ref{conj:con1} posits that for a model with predator dependent response, so exhibiting strong interference, AF can increase the deficiency by exactly 1. The dynamical consequences of this cannot be strictly quantified at this juncture. This is easily seen via the examples presented where the AF in RD and BD models increases the number of equilibrium, creating a saddle node possibility, but no higher codimensional bifurcations were reported. This is in contrast to what is seen with the CM response. A possibility here is that a richer (higher codimensional) dynamics, may depend on a minimum deficiency of the baseline model - but this remains unproven. Also, a rigorous proof of conjectures \ref{conj:con1}-\ref{conj:con3}, under the actions $O1-O2$, is under current investigation. What is most interesting here, is that although methods of \cite{gutierrez2023deficiency, banaji2025inheritance} allow us to prove a result such as Theorem \ref{thm:t51}, for the biological control models with predator dependent response considered, (where adding AF only increases the deficiency), the computations via our devised tool \emph{CRNTAnalysis}, \cite{Biswas_CRNTAnalysis_Chemical_Reaction}, shows that this ``gap" is tighter than what we can prove - to this end we posit Conjecture \ref{conj:con1}.

From a biological perspective, our results highlight that the provision of additional food to predators is a double-edged strategy. While supplementary food can support predator persistence and enhance pest suppression, excessive or poorly balanced provisioning may lead
to unintended dynamical outcomes such as oscillatory dynamics, or multi-stability. Predator interference also plays a crucial role in regulating these effects by limiting predator growth and stabilizing the ecosystem. Overall, the present study demonstrates that the combined effects of additional food and predator interference can produce a wide variety of ecological dynamics, ranging from stable coexistence to oscillations and complex bifurcation structures. These results emphasize the importance of carefully balancing predator supplementation strategies in biological control programs.
The dynamics pose several questions to be answered further in future works which may extend this framework in several directions. For instance, spatial heterogeneity, time delays associated with handling or digestion processes, or stochastic environmental fluctuations could significantly influence the system dynamics. In addition, incorporating adaptive predator foraging behavior or prey refuge mechanisms may further improve the realism of the model. Such extensions would provide deeper insight into the design of sustainable pest management strategies.

\bibliographystyle{sn-aps}
\bibliography{Biblio.bib}

\end{document}